\documentclass[10pt,pra,aps,twocolumn,longbibliography,superscriptaddress,floatfix]{revtex4-2}
\usepackage[dvipsnames]{xcolor}
\usepackage[left=1.2cm,right=1.2cm,top=1.2cm,bottom=1.2cm]{geometry}
\definecolor{mediumpersianblue}{rgb}{0.0, 0.4, 0.65}
\definecolor{persianred}{rgb}{0.8, 0.2, 0.2}
\definecolor{persianorange}{rgb}{0.85, 0.56, 0.35}
\usepackage[colorlinks=true,citecolor=persianred,linkcolor=mediumpersianblue,urlcolor=mediumpersianblue]{hyperref}
\usepackage[utf8]{inputenc}
\usepackage{graphicx}
\usepackage{amsmath}
\usepackage{amssymb}
\usepackage{bm}
\usepackage{physics}
\usepackage{braket}
\usepackage{array}
\usepackage{booktabs}
\usepackage{tabularx}
\usepackage{xspace}
\usepackage{enumitem}
\usepackage{listings}
\usepackage{dsfont}

\definecolor{codegray}{rgb}{0.5,0.5,0.5}
\definecolor{backcolour}{rgb}{0.95,0.95,0.92}

\lstdefinestyle{mystyle}{
    language=Python,
    backgroundcolor=\color{backcolour},
    commentstyle=\color{persianred},
    keywordstyle=\color{persianorange},
    numberstyle=\tiny\color{codegray},
    stringstyle=\color{mediumpersianblue},
    basicstyle=\ttfamily\footnotesize,
    breakatwhitespace=false,
    breaklines=true,
    captionpos=b,
    keepspaces=true,
    numbers=left,
    numbersep=5pt,
    showspaces=false,
    showstringspaces=false,
    showtabs=false,
    tabsize=2,
    upquote=true
}
\lstdefinestyle{output}{
    basicstyle=\ttfamily\footnotesize,
    backgroundcolor=\color{white},
    frame=l,
    framerule=0.6pt,
    rulecolor=\color{codegray},
    numbers=none,
    breaklines=true,
    keepspaces=true,
    showstringspaces=false,
    xleftmargin=1em,
    extendedchars=true,
    literate={┍}{{$\ulcorner$}}1 {┑}{{$\urcorner$}}1
             {┕}{{$\llcorner$}}1 {┙}{{$\lrcorner$}}1
}
\newcommand{\Qibo}{\texttt{Qibo}\xspace}
\newcommand{\Qiboml}{\texttt{Qiboml}\xspace}
\newcommand{\Qibojit}{\texttt{Qibojit}\xspace}
\newcommand{\Qibolab}{\texttt{Qibolab}\xspace}
\newcommand{\Qibocal}{\texttt{Qibocal}\xspace}
\newcommand{\qinfo}{\texttt{quantum\_info}\xspace}
\newcommand{\NumPy}{\texttt{NumPy}\xspace}
\newcommand{\Numba}{\texttt{Numba}\xspace}
\newcommand{\CuPy}{\texttt{CuPy}\xspace}
\newcommand{\TensorFlow}{\texttt{TensorFlow}\xspace}
\newcommand{\PyTorch}{\texttt{PyTorch}\xspace}

\newcommand{\Qiskit}{\texttt{Qiskit}\xspace}
\newcommand{\QiskitAer}{\texttt{Qiskit-Aer}\xspace}
\newcommand{\Cirq}{\texttt{Cirq}\xspace}
\newcommand{\QuTiP}{\texttt{QuTiP}\xspace}
\newcommand{\PennyLane}{\texttt{PennyLane}\xspace}
\newcommand{\PyQuil}{\texttt{PyQuil}\xspace}
\newcommand{\Forest}{\texttt{Forest~Benchmarking}\xspace}
\newcommand{\Stim}{\texttt{Stim}\xspace}

\newcommand{\ie}{\emph{i.e.}\xspace}
\newcommand{\eg}{\emph{e.g.}\xspace}
\newcommand{\kket}[1]{|#1\rangle\!\rangle}
\newcommand{\bbra}[1]{\langle\!\langle #1|}
\newcommand{\id}{\mathds{1}}

\begin{document}

\title{A comprehensive quantum information module for Qibo}

\preprint{}

\newcommand{\TII}{\affiliation{Quantum Research Center, Technology Innovation Institute, Abu Dhabi, UAE}}
\newcommand{\MI}{\affiliation{TIF Lab, Dipartimento di Fisica, Universit\`a degli Studi di Milano, Italy}}
\newcommand{\INFNUNIMI}{\affiliation{INFN, Sezione di Milano, I-20133 Milan, Italy}}
\newcommand{\UAM}{\affiliation{Instituto de F\'{i}sica Te\'{o}rica, UAM/CSIC, Universidad Aut\'{o}noma de Madrid, Madrid, Spain}}
\newcommand{\ANU}{\affiliation{School of Computing, The Australian National University, Canberra, ACT, Australia}}
\newcommand{\NTU}{\affiliation{Nanyang Quantum Hub, School of Physical and Mathematical Sciences, Nanyang Technological University, Singapore}}
\newcommand{\LIPSIX}{\affiliation{Laboratoire d'Informatique de Paris 6, CNRS, Sorbonne Universit\'{e}, Paris, France}}

\author{Renato M.~S. Farias}
\email{renato.mello@tii.ae}
\TII

\author{Andrea Papaluca}
\MI
\ANU

\author{Alejandro Sopena}
\TII

\author{Andr{\'e} J. Ferreira-Martins}
\TII
\LIPSIX

\author{Yelyzaveta Kolesnyk}
\TII

\author{Raghavendra D. Peddinti}
\TII

\author{Ingo Roth}
\TII

\author{Thais L. Silva}
\TII

\author{Leandro Aolita}
\TII

\author{Stefano Carrazza}
\MI
\INFNUNIMI
\TII

\begin{abstract}
We present \qinfo, the quantum information module of \Qibo, an open-source, full-stack framework for quantum simulation, hardware control, and calibration.
It provides random ensembles of states, unitaries, and channels; figures of merit for states, channels, and parametrised circuits; entropies and entanglement measures; conversions among six channel representations; quantum networks; and backend-agnostic linear algebra.
We also describe two simulators built around it: the \texttt{CliffordBackend}, which evolves stabiliser tableaux, and the \texttt{HammingWeightBackend}, which efficiently simulates Hamming-weight-preserving circuits.
Almost every function is written once against the \Qibo backend interface and runs unchanged on multi-threaded CPUs, GPUs, and differentiable backends.
We describe the design, illustrate each component with short examples, and benchmark against other open-source libraries.
Finally, we demonstrate these components in three applications: a $150$-qubit portfolio optimisation, the prediction of barren plateaus from dynamical Lie algebras, and the certification of noisy Greenberger--Horne--Zeilinger states on thousands of qubits.
\end{abstract}

\maketitle

{\hypersetup{linkcolor=black}\tableofcontents}

%%%%%%%%%%%%%%%%%%%%%%%%%%%%%%%%%%%%%%%%%%%%%%%%%%%%%%%
\section{Introduction}
\label{sec:introduction}
%%%%%%%%%%%%%%%%%%%%%%%%%%%%%%%%%%%%%%%%%%%%%%%%%%%%%%%

Most of the day-to-day work in quantum computing research does not happen on a quantum processor.
Before and after every experiment or simulation, there is a layer of classical post-processing written in the language of quantum information theory~\cite{NielsenChuang2010, Watrous2018, Wilde2017, Bengtsson2017}.
For instance, one compares a prepared state with its target through a fidelity or a trace distance~\cite{Uhlmann1976, Jozsa1994, FuchsVanDeGraaf1999}, quantifies how much entanglement a circuit generates~\cite{Horodecki2009, MeyerWallach2002, Sim2019}, converts a noise model from a set of Kraus operators into a Choi matrix or a Pauli transfer matrix~\cite{Choi1975, Wood2015}, or samples random states and unitaries to estimate how expressive an ansatz is~\cite{Sim2019, Nakaji2021}.
These operations are well defined, but implementing them for every new project takes time, and implementing them efficiently for large systems takes more: \eg, a fidelity between mixed states requires a matrix square root, a Haar-random unitary requires a QR decomposition followed by a phase correction~\cite{Mezzadri2007}, and a change of channel representation requires the right reshaping and permutation of indices.
A tested library removes this overhead, allowing the same code to run on accelerated hardware.
It also fixes a single set of conventions, which otherwise differ from one reference to the next, such as whether the fidelity is squared~\cite{NielsenChuang2010, Jozsa1994}, whether matrices are vectorised by rows or by columns~\cite{Wood2015, Watrous2018}, and the ordering of qubits~\cite{Qiskit2024, Cirq2024}.
Since a mismatched convention still produces a valid-looking matrix, such inconsistencies can propagate silently into results.

For this reason, several open-source quantum software packages ship with some quantum information toolbox.
\Qiskit~\cite{Qiskit2024} and \Cirq~\cite{Cirq2024} provide functions for states, channels, and distances alongside their circuit simulators; \QuTiP~\cite{Qutip2026} offers a rich set of tools aimed at open quantum systems; and \Forest~\cite{Forest2019} collects routines for quantum characterisation~\cite{Eisert2020QuantumCertification, Kliesch2021TheoryCertification} on top of \PyQuil~\cite{Pyquil2016}.
A few of these packages are not tied to a single array library: the quantum information functions of \PennyLane~\cite{Pennylane2022} accept \NumPy~\cite{Harris2020}, \texttt{JAX}~\cite{Jax}, and \PyTorch~\cite{Pytorch2019} arrays, and \QuTiP~$5$ can store its objects in \texttt{JAX} or \CuPy~\cite{Cupy2017} arrays through dedicated plug-ins.
This support, however, usually covers only part of the toolbox. In \Qiskit and \Cirq, for instance, circuits can be simulated on a graphics processing unit (GPU) through separate packages, \QiskitAer~\cite{Qiskit2024, Doi2020} and \texttt{qsim}~\cite{qsim2026}, but the quantum information functions that act on the results run on \NumPy arrays.
These tools also remain separate from the software that controls and calibrates the hardware on which the data are taken, especially for self-hosted devices.
Table~\ref{tab:feature_matrix} compares their quantum information functionalities with those of \qinfo feature by feature.

\begin{table*}[p]
\scriptsize
\renewcommand{\arraystretch}{1.15}
\setlength{\tabcolsep}{3pt}
\begin{ruledtabular}
\begin{tabular}{@{}>{\raggedright\arraybackslash}p{1.05cm}>{\raggedright\arraybackslash}p{2.15cm}>{\raggedright\arraybackslash}p{2.75cm}>{\raggedright\arraybackslash}p{1.9cm}>{\raggedright\arraybackslash}p{2.1cm}>{\raggedright\arraybackslash}p{2.15cm}>{\raggedright\arraybackslash}p{1.95cm}>{\raggedright\arraybackslash}p{1.55cm}@{}}
Library & Ensembles & Metrics and entropies & Entanglement and magic & Channels & Linear algebra & Diagnostics and utilities & Arrays \\
\hline
\Qibo
& Haar states, unitaries, isometries; Hilbert--Schmidt, Ginibre, Bures density matrices;
Gaussian, Hermitian, stochastic matrices; channels (including BCSZ), Clifford, Pauli, IQP
circuits
& Purity, impurity; fidelity, infidelity, $A$-, $N$-, Chen, geometric-mean, max fidelities;
trace, Bures, Hilbert--Schmidt, Hellinger, total-variation distances, Bures angle,
Hilbert--Schmidt inner product, Hellinger fidelity and shot error; process fidelity and
infidelity, average gate fidelity, gate error, diamond norm; QFIM; von Neumann, R\'enyi,
Tsallis (classical, quantum, relative), linear, conditional, mutual, relative entropy of
coherence
& Concurrence, EoF, negativity, log-negativity, entanglement entropy, entanglement fidelity,
Meyer--Wallach, entangling capability, stabiliser R\'enyi entropy
& Choi, Liouville, Pauli--Liouville, $\chi$, Kraus, Stinespring (all conversions), with
user-chosen vectorisation order and Pauli-basis order and normalisation; quantum networks
and combs, link product
& Partial trace, partial transpose; (un)vectorisation, Pauli basis and basis changes;
commutators, Lie closure, Lanczos; matrix exponential, logarithm, power, square root;
singular-value, Schmidt, Schur, cosine--sine decompositions; \texttt{Clifford} objects and
stabiliser backend
& Expressibility, frame potential, Haar and PQC integrals; Hamming weight and distance,
fast Hadamard transform, permutation decomposition
& \NumPy, \Numba, \CuPy, \TensorFlow, \PyTorch; in development: \texttt{JAX} \\
\hline
\Qiskit
& Haar states, unitaries; Hilbert--Schmidt, Bures density matrices; Hermitian matrices;
channels, Clifford, Pauli, CNOT-dihedral
& Purity; state, process, average gate fidelity; Hellinger distance, diamond norm; von
Neumann, Shannon, mutual information
& Concurrence, EoF, negativity
& Choi, Liouville, Pauli--Liouville, $\chi$, Kraus, Stinespring
& Partial trace, partial transpose; commutators, symplectic Pauli tools; matrix power;
Schmidt decomposition; \texttt{Clifford} objects and stabiliser states
& ---
& \NumPy \\
\hline
\Cirq
& Haar states, unitaries; Hilbert--Schmidt density matrices
& State fidelity; von Neumann entropy
& Entanglement fidelity
& Choi, Liouville, Kraus
& Partial trace; Clifford tableaux and stabiliser states
& ---
& \NumPy \\
\hline
\QuTiP~5
& Haar states, unitaries; Ginibre, Hilbert--Schmidt, pure, fixed-spectrum density matrices;
Hermitian, stochastic matrices; Kraus maps, BCSZ channels
& Purity; fidelity, trace, Bures, Hellinger, Hilbert distances, Bures angle; process and
average gate fidelity, unitarity, diamond norm; von Neumann, linear, relative,
conditional, mutual
& Concurrence, negativity, entangling power
& Choi, Liouville, $\chi$, Kraus, Stinespring
& Partial trace, partial transpose; vectorisation; matrix exponential, logarithm, square
root
& ---
& \NumPy, \texttt{SciPy} sparse; \texttt{JAX}, \CuPy via plug-ins \\
\hline
\PennyLane
& ---
& Purity; fidelity, trace distance; von Neumann, relative, mutual, min-, max-entropy
& Entanglement entropy
& Choi (from Kraus)
& Partial trace; Lie closure, structure constants, Cartan decomposition; Pauli arithmetic;
Clifford device via \Stim
& ---
& \NumPy, \PyTorch, \texttt{JAX}; \TensorFlow (deprecated) \\
\hline
\texttt{Forest} \texttt{Bench.}
& Haar states, unitaries; Ginibre, Bures density matrices; Gaussian matrices; BCSZ channels
& Purity, impurity; fidelity, infidelity; trace, Bures, Hilbert--Schmidt, total-variation
distances, Bures angle, Hilbert--Schmidt inner product, Chernoff bound; process fidelity
and infidelity, diamond norm
& Entanglement fidelity
& Choi, Liouville, Pauli--Liouville, $\chi$, Kraus; projections onto physical channels
& Partial trace; (un)vectorisation, Pauli basis changes
& ---
& \NumPy \\
\end{tabular}
\end{ruledtabular}
\caption{\textbf{Feature-by-feature comparison of the \qinfo module of \Qibo with
related open-source libraries.} ``Ensembles'' lists the random objects that can be sampled
and, for density matrices, the available measures. ``Channels'' lists the supported
superoperator representations, named with the conventions of this paper rather than those of each library; ``Linear algebra'' also lists Lie-algebraic and stabiliser tools; ``Arrays''
lists the array libraries the functions run on. A dash means no dedicated function. Entries were checked against the source code of the versions listed in
Table~\ref{tab:libraries} (for \PennyLane, \texttt{0.44.0}). All six libraries are distributed under the Apache-2.0 licence,
except \QuTiP (BSD-3-Clause).
Abbreviations: instantaneous quantum polynomial-time (IQP); Bruzda--Cappellini--Sommers--{\.Z}yczkowski
(BCSZ); entanglement of formation (EoF); quantum Fisher information matrix (QFIM); parametrised quantum circuit (PQC).}
\label{tab:feature_matrix}
\end{table*}

In this work, we present \qinfo, the quantum information module of \Qibo~\cite{Efthymiou2021, Carrazza_2023, QiboZenodo}, an open-source, full-stack framework for quantum simulation, hardware control, and calibration.
The module exposes more than $130$ public functions and classes, organised into submodules that cover the generation of random quantum objects; distance and resource measures for states and channels; entropies and entanglement quantifiers; transformations between superoperator representations; quantum networks; and a set of linear algebra and utility routines.
Conventions are exposed rather than fixed: the vectorisation order and the normalisation and ordering of the Pauli basis are chosen by the user, and every function that depends on them follows the same choice, from the sampling of random channels to basis changes and conversions between representations. Because all submodules exchange plain backend arrays, the output of one function, such as a random channel or a reduced density matrix, can be passed directly to another, whether it computes an entropy, a figure of merit, or a different representation.
We also describe two specialised simulators of \Qibo built around the module: a stabiliser (Clifford) simulator and a simulator restricted to subspaces of fixed Hamming weight.

The design goal of \qinfo is that the same function call runs unchanged on any of the array libraries supported by \Qibo, namely \NumPy, \Numba~\cite{Numba2015} and \CuPy through \Qibojit~\cite{Efthymiou2022}, and \TensorFlow~\cite{Tensorflow2015} and \PyTorch through \Qiboml~\cite{Qiboml2025}.
As a consequence, almost every quantity in the module can be computed on multi-threaded central processing units (CPUs) and GPUs, and, for differentiable backends, it can enter a gradient-based optimisation loop.
Because \qinfo shares the backend abstraction with the rest of \Qibo, the same quantities can be evaluated on states and channels obtained from simulations, or reconstructed from experiments run through \Qibolab~\cite{Efthymiou2024} and characterised with \Qibocal~\cite{qibocal_paper}.

The rest of the paper is organised as follows.
In Sec.~\ref{sec:design}, we describe the structure of the module and the way it interacts with the \Qibo backends.
Sections~\ref{sec:states} to \ref{sec:tools} cover the submodules, grouped by the objects they act on: quantum states, quantum channels, and the bases and linear algebra routines used throughout.
Section~\ref{sec:simulators} describes the two specialised simulators.
Each section introduces the relevant definitions, shows how the functionalities are used through short code examples, and, where an equivalent implementation exists in other libraries, compares runtimes.
In Sec.~\ref{sec:applications}, three applications combine these components: a $150$-qubit portfolio optimisation, the prediction of barren plateaus from dynamical Lie algebras, and a simulation of the certification of noisy Greenberger--Horne--Zeilinger (GHZ) states on thousands of qubits.
Section~\ref{sec:conclusion} summarises the work and discusses future developments, and Appendix~\ref{sec:benchmark_setup} details the setup of all performance benchmarks.
All code snippets in this paper were run with \Qibo \texttt{0.3.6}, and the outputs printed below them are the actual outputs of those runs, while the benchmarks used the versions listed in Table~\ref{tab:libraries} (Appendix~\ref{sec:benchmark_setup}).

%%%%%%%%%%%%%%%%%%%%%%%%%%%%%%%%%%%%%%%%%%%%%%%%%%%%%%%
\section{Software design}
\label{sec:design}
%%%%%%%%%%%%%%%%%%%%%%%%%%%%%%%%%%%%%%%%%%%%%%%%%%%%%%%

The \qinfo module is organised into the submodules listed in Table~\ref{tab:submodules}, each grouping functions by task.
Every public function is exposed at the top level, so imports directly from \texttt{qibo.quantum\_info} work as well.
Wherever possible, inputs and outputs are plain arrays of the active backend.
The output of a \Qibo circuit simulation can therefore be fed directly into any function of the module.
The exceptions follow the structure of the objects themselves. For instance, Kraus representations are lists of operators, functions that characterise parametrised circuits take a \Qibo \texttt{Circuit}, and the \texttt{Clifford}, \texttt{HammingWeightResult}, and quantum network classes hold objects that do not have a natural representation as a single dense array.

\begin{table}[t]
\small
\begin{tabularx}{\columnwidth}{@{}>{\raggedright\arraybackslash}p{0.36\columnwidth}>{\raggedright\arraybackslash}X@{}}
\toprule
\textbf{Submodule} & \textbf{Content} \\
\midrule
\texttt{random\_ensembles} & Random states, unitaries, isometries, channels, Clifford and Pauli operators, Hamiltonians, Gaussian and stochastic matrices, and IQP circuits \\
\texttt{metrics} & Distances, fidelities, and figures of merit for states and channels, including the diamond norm; expressibility, frame potential, and quantum Fisher information matrix of circuits \\
\texttt{entropies} & Classical and quantum entropies, relative entropies, mutual information, and stabiliser R\'enyi entropy \\
\texttt{entanglement} & Entanglement measures for states, the entanglement fidelity of channels, and the entangling capability of circuits \\
\texttt{superoperator\_\allowbreak transformations} & Vectorisation and the conversions among the Choi, Liouville, Pauli--Liouville, Kraus, $\chi$, and Stinespring representations \\
\texttt{quantum\_networks} & Quantum networks, combs, and channels, with the link product to compose them \\
\texttt{clifford} & \texttt{Clifford} object returned by the stabiliser simulator \\
\texttt{hamming\_weight} & \texttt{HammingWeightResult} object returned by the fixed-Hamming-weight simulator \\
\texttt{basis} & Pauli bases and the change of basis to and from the computational basis \\
\texttt{linalg\_operations} & Backend-agnostic linear algebra: (anti)commutators, partial traces and transposes, matrix functions, decompositions, Lanczos method, and Lie closure \\
\texttt{utils} & Classical distances between distributions, Hamming weight and distance, Hadamard transform, Haar and circuit moment integrals, and permutation decomposition \\
\bottomrule
\end{tabularx}
\caption{Submodules of \qinfo as of \Qibo~\texttt{0.3.6}.}
\label{tab:submodules}
\end{table}

\subsection{Backend-agnostic implementation}

Almost all functions accept an optional \texttt{backend} argument; the few that do not, such as the commutators and the Hamming weight and distance, do not need one, since they act only through the arithmetic of their inputs or on classical bitstrings.
When omitted, the function uses the global backend selected with \texttt{qibo.set\_backend}; otherwise it uses the backend object that was passed.
In practice, switching the hardware on which a quantity is evaluated takes a single line:

\vspace{0.3cm}
\begin{lstlisting}
from qibo import set_backend
from qibo.quantum_info import (
    random_density_matrix,
    von_neumann_entropy,
)

# Any Qibo backend: numpy, qibojit (numba,
# cupy), qiboml (pytorch, tensorflow)
set_backend("qibojit", platform="cupy")

nqubits = 12
dims = 2**nqubits

rho = random_density_matrix(dims, seed=10)
entropy = von_neumann_entropy(rho)
\end{lstlisting}
\vspace{0.3cm}

\noindent Here, the random density matrix is generated directly on the GPU, and its entropy is computed there as well.
The other examples in this paper instead create the backend explicitly, pass it to every \Qibo function, and use the array methods of the backend (\eg \texttt{backend.sum} or \texttt{backend.default\_rng}), so that the whole computation is pinned to the chosen backend.

This portability is built into the module's implementation.
Each function in \qinfo resolves the backend and performs its numerical work through it, either using the general array methods provided by every backend, such as matrix products, traces, and eigendecompositions, or with a set of methods specific to quantum information.
Inputs are cast to the native array type of the backend only when necessary, for instance when they come from a different backend; most random objects, in particular, are generated directly by the backend and need no conversion.
The methods specific to quantum information are written once, in a private module, against a \NumPy-like interface.
When a backend is instantiated, it loads its own copy of this module and binds it to its own array engine, so the same code runs as \NumPy code on the \NumPy backend, as \CuPy code on a GPU, or as \PyTorch code that records the computational graph for automatic differentiation.
A backend can also replace any of these methods with its own implementation, to compute faster or to avoid converting arrays to and from \NumPy, as the \Numba backend of \Qibojit does for vectorisation, reshuffling, and the construction of Pauli bases. Otherwise, a new backend inherits the whole module as soon as it implements the basic array operations.

\subsection{Integration with the \Qibo ecosystem}

Much of \Qibo is itself built on top of \qinfo.
The noise channels in \texttt{qibo.gates} obtain their Liouville and Pauli--Liouville representations from the superoperator and basis transformations.
The tomography routines, for states~\cite{NielsenChuang2010, James2001, Hradil1997, Lvovsky2004, Smolin2012, BeckTeboulle2009, BravyiSheldon2021}, for processes~\cite{ChuangNielsen1997}, and with classical shadows~\cite{Huang2020, Chen2021, Innocenti2023, Farias_2025}, use the Pauli basis, the fast Hadamard transform, random Clifford operators, and the conversions from Pauli--Liouville to Choi and Liouville matrices.
Error mitigation draws random Clifford operators for the training circuits in Clifford data regression~\cite{Czarnik2021} and random Pauli operators for randomised readout mitigation~\cite{vandenBerg2022}.
The circuit callbacks that monitor entanglement entropy and fidelity during a simulation call the corresponding module functions.
Other parts of \Qibo use it as a toolbox: the double-bracket algorithms~\cite{Gluza2024} rely on its commutators, the transpiler on the Schmidt decomposition~\cite{KrausCirac2001}, and the data encoders on the decomposition of permutations~\cite{LiLuo2025}.

Outside \Qibo, \Qiboml provides the differentiable backends on which the functions of the module can be used inside a training loop, and its models use the module directly, for instance, the infidelity as the cost function of the variational quantum linear solver~\cite{BravoPrieto2023}.
\Qibocal uses fidelity and partial trace in its state tomography protocols.

\subsection{Availability and testing}
\label{sec:availability}

\qinfo is part of \Qibo, which is released under the Apache License~2.0 at \url{https://github.com/qiboteam/qibo} and can be installed with \texttt{pip install qibo}.
The documentation at \url{https://qibo.science} lists all public functions of the module, along with their definitions and references.
The test suite runs each test on every backend available on the machine, so that the same results are checked on CPUs and GPUs.
The scripts used for the benchmarks of this paper, together with the resulting data, are available at \url{https://github.com/qiboteam/quantum-info-data}.

%%%%%%%%%%%%%%%%%%%%%%%%%%%%%%%%%%%%%%%%%%%%%%%%%%%%%%%
\section{Quantum states}
\label{sec:states}
%%%%%%%%%%%%%%%%%%%%%%%%%%%%%%%%%%%%%%%%%%%%%%%%%%%%%%%

This section covers the submodules whose functions act mainly on quantum states: the random ensembles, which also sample the unitaries, channels, and other operators used in the rest of the paper; the classical and quantum entropies; the entanglement measures; and the figures of merit for states and parametrised circuits, while those for channels are left to Sec.~\ref{sec:channel_metrics}.

\subsection{Random ensembles}
\label{sec:random}

Randomness enters quantum information at many points: randomised benchmarking averages over random Clifford sequences~\cite{Knill2008}, classical shadows measure in random bases~\cite{Huang2020, Elben2023RandomizedMeasurement}, the typical entanglement of Haar-random states is the reference point for thermalisation~\cite{Page1993, PopescuShortWinter2006}, and the expressibility of a variational ansatz is measured against the Haar distribution~\cite{Sim2019, Nakaji2021}.
In each case, the conclusions depend on the distribution from which the objects are drawn.
The \texttt{random\_ensembles} submodule therefore explicitly names the measure -- such as the Haar, Hilbert--Schmidt, or Bures measure -- and lets the user choose it wherever more than one is available.

Pure states are sampled from the Haar measure by normalising a vector of independent complex Gaussian entries, or real ones if a real \texttt{dtype} is requested (\texttt{random\_statevector}).
Haar-random unitaries are obtained from the QR decomposition of a Ginibre matrix with the phase correction of Ref.~\cite{Mezzadri2007}, which \texttt{random\_unitary} applies when \texttt{measure="haar"}; by default, the function returns instead $e^{-iH/2}$ for a random Hermitian $H$, which is not Haar distributed.
The module also samples isometries~\cite{Mezzadri2007}, Hermitian and Gaussian matrices, and the Euler angles of single-qubit rotations distributed according to the Haar measure on $\mathrm{SU}(2)$.

Mixed states follow the induced measures of Ref.~\cite{Zyczkowski2001}: in \texttt{random\_density\_matrix} with \texttt{metric="ginibre"}, a $d\times r$ Ginibre matrix $G$ gives $\varrho = G\,G^{\dagger}/\tr(G\,G^{\dagger})$ of rank $r$, and the default Hilbert--Schmidt measure, \texttt{metric="hilbert-schmidt"} (the default), is the case $r = d$.
Setting \texttt{metric="bures"} switches to the Bures measure, sampled with the algorithm of Ref.~\cite{Osipov2010}.
The result can be returned in the computational basis or directly as a vector in the Pauli basis.

Random channels are either unitary, generated by default by $e^{-iH/2}$ or Haar-random with \texttt{measure="haar"}, or drawn from the Bruzda--Cappellini--Sommers--\.{Z}yczkowski (BCSZ) distribution of a given Kraus rank~\cite{Bruzda2009}, and \texttt{random\_quantum\_channel} returns them in any of the representations of Sec.~\ref{sec:superop}.
Clifford operators are sampled uniformly from the $n$-qubit Clifford group with the algorithm of Ref.~\cite{Bravyi2021}, as a circuit or as a \texttt{Clifford} object (\texttt{random\_clifford}).
Further functions build circuits of random Pauli layers or their matrices (\texttt{random\_pauli}), random Hamiltonians given directly in the Pauli basis together with their spectrum (\texttt{random\_pauli\_hamiltonian}), instantaneous quantum polynomial (IQP) circuits~\cite{Shepherd2009} whose diagonal layer has all-to-all connectivity by default (\texttt{random\_iqp}), and (bi)stochastic matrices for classical noise models (\texttt{random\_stochastic\_matrix}).

All of these functions accept a \texttt{seed}.
Passing a random number generator, such as the one returned by \texttt{backend.default\_rng} in the example below, produces a stream of independent but reproducible samples.
The snippet checks two classic results of random matrix theory: the average entanglement entropy of a Haar-random state of $8$ qubits across a balanced cut, given by Page's formula~\cite{Page1993, FoongKanno1994, Sen1996}, and the average purity of mixed two-qubit states under the Hilbert--Schmidt and Bures measures, $\mu_{\mathrm{HS}}$ and $\mu_{\mathrm{B}}$, $\mathbb{E}_{\varrho\sim\mu_{\mathrm{HS}}}[\tr(\varrho^{2})] = 2\,d/(d^{2}+1)$~\cite{Zyczkowski2001} and $\mathbb{E}_{\varrho\sim\mu_{\mathrm{B}}}[\tr(\varrho^{2})] = (5\,d^{2}+1)/[2\,d\,(d^{2}+2)]$~\cite{Osipov2010}, respectively.

\vspace{0.3cm}
\begin{lstlisting}
import math
from qibo.backends import NumpyBackend
from qibo.quantum_info import (
    entanglement_entropy, purity,
    random_density_matrix, random_statevector)

backend = NumpyBackend()
rng = backend.default_rng(42)
nqubits, nA, N = 8, 4, 500
# Haar states: entropy of 4|4 qubit cut
S = [entanglement_entropy(
        random_statevector(
            2**nqubits, seed=rng,
            backend=backend),
        bipartition=list(range(nA, nqubits)),
        base=math.e,
        backend=backend)
     for _ in range(N)]
m = 2**nA  # Page (1993): m = n_B = 16
page = sum(1 / k for k in range(m + 1, m * m + 1))
page -= (m - 1) / (2 * m)
print(f"<S_A> = {backend.mean(S):.4f}, "
      f"Page = {page:.4f}")

# Mean purity: Hilbert-Schmidt vs Bures, d=4
d = 4
for metric in ["hilbert-schmidt", "bures"]:
    P = [purity(random_density_matrix(
            d, metric=metric, seed=rng,
            backend=backend), backend=backend)
         for _ in range(4000)]
    print(f"{metric:>15}: <tr rho^2> = "
          f"{backend.mean(P):.4f}")
print(f"exact: HS {2*d/(d**2+1):.4f}, "
      f"Bures {(5*d**2+1)/(2*d*(d**2+2)):.4f}")
\end{lstlisting}
\begin{lstlisting}[style=output]
<S_A> = 2.2755, Page = 2.2749
hilbert-schmidt: <tr rho^2> = 0.4707
          bures: <tr rho^2> = 0.5624
exact: HS 0.4706, Bures 0.5625
\end{lstlisting}
\vspace{0.3cm}

\noindent Both averages agree with the exact values to three digits, and the two measures give clearly different purities: Bures-distributed states are, on average, purer.

\begin{figure*}[t]
    \centering
    \includegraphics[width=0.9\textwidth]{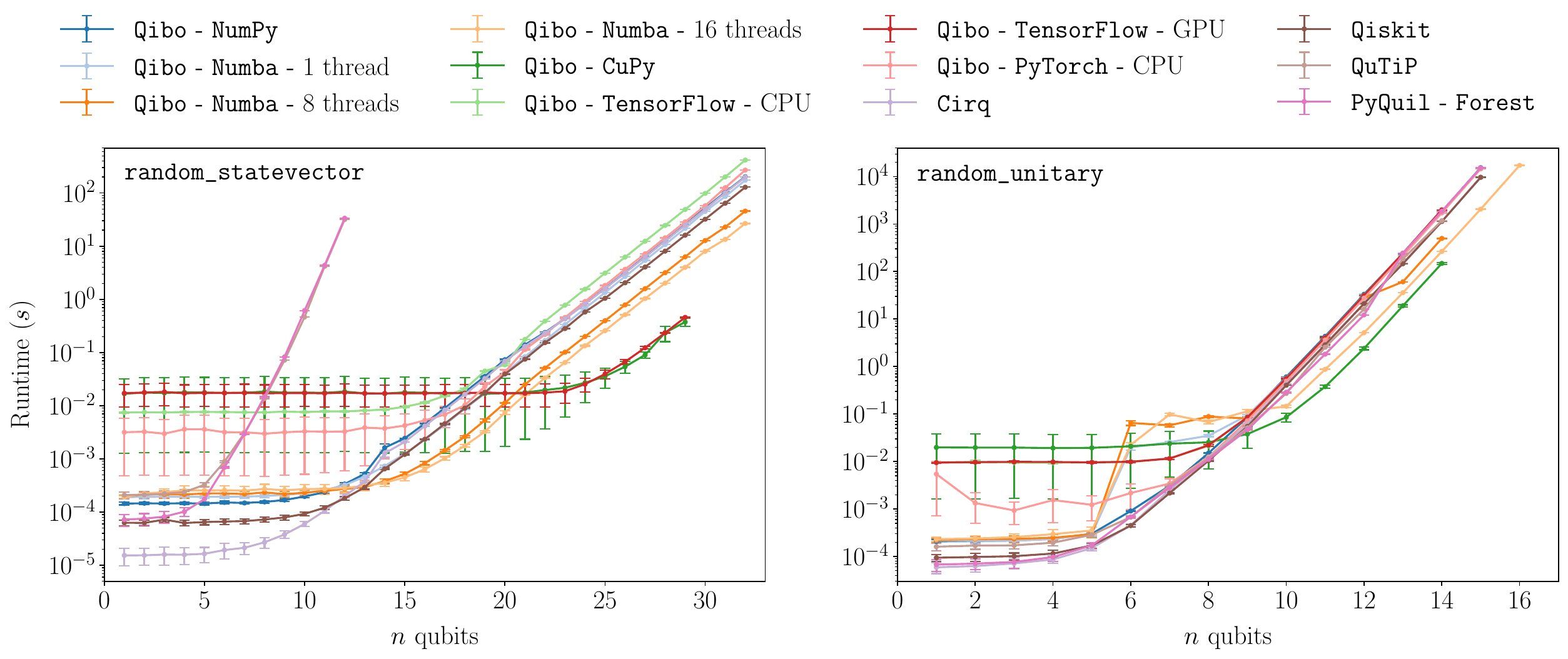}
    \caption{
        \textbf{Runtime of Haar-random sampling.}
        Average runtime of the generation of an $n$-qubit Haar-random statevector (\emph{left}) and of a $2^{n}\times 2^{n}$ Haar-random unitary (\emph{right}) with several \Qibo backends and other libraries, as a function of the number of qubits $n$.
        Each point is the mean over $10$ calls; the error bars are the standard error of the mean.
    }
    \label{fig:random_statevector}
\end{figure*}

Checks like this one draw thousands of samples, and applications such as randomised benchmarking or classical shadows need many more, often of larger objects, so the cost of each draw matters.
Figure~\ref{fig:random_statevector} compares the runtime of \texttt{random\_statevector} (left panel) and \texttt{random\_unitary} (right panel) with their counterparts in \Cirq, \Qiskit, \QuTiP, and \Forest.
Sampling a statevector is dominated by the generation of $2^{n+1}$ Gaussian numbers.
On a single thread, the \NumPy backend is on par with \Cirq and about $1.6$ times slower than \Qiskit, while the runtimes of \QuTiP and \Forest grow as $8^{n}$, as for the sampling of a Haar-random unitary.
For large $n$, the multi-threaded backend pulls ahead: at $n = 32$, the \Numba backend with $16$ threads is about eight times faster than the \NumPy backend, while the GPU backends reach $n = 29$, the largest size that fits in their memory.
Haar-random unitaries (right panel of Fig.~\ref{fig:random_statevector}) are much more demanding, since a QR decomposition of a $2^{n}\times 2^{n}$ matrix costs $\mathcal{O}(8^{n})$ operations.
At $n = 14$, \Cirq, \Qiskit, and \QuTiP take about $1.1\times10^{3}\,$s, while the single-threaded \Qibo backends and \Forest take about $1.8\times10^{3}\,$s.
The \Numba backend with $8$ and $16$ threads is about four and seven times faster than the \NumPy backend, and the \CuPy backend is about twelve times faster, whereas the \TensorFlow GPU backend takes the same time as on the CPU, apparently because its QR decomposition does not run on the device.
The left panel of Fig.~\ref{fig:entropy} shows the same comparison for \texttt{random\_density\_matrix} with the Hilbert--Schmidt measure, whose cost is set by a $2^{n}\times 2^{n}$ matrix product: the single-threaded libraries again coincide, and the \Numba backend is about six times faster at $n = 12$.
In this and the following benchmarks, the \CuPy and \TensorFlow GPU times were measured without synchronising the device (App.~\ref{sec:benchmark_setup}), and at small sizes the averages of the GPU backends are dominated by their first call.

\subsection{Entropies}
\label{sec:entropies}

The \texttt{entropies} submodule implements most entropies in pairs: the von Neumann, relative, R\'enyi, and Tsallis entropies and the mutual information each have a classical counterpart that acts on probability distributions~\cite{NielsenChuang2010, Wilde2017}, such as the measurement frequencies returned by a circuit execution.
On the classical side, the module provides the Shannon entropy and the classical mutual information~\cite{Shannon1948}, the Kullback--Leibler (relative) entropy~\cite{KullbackLeibler1951}, and the R\'enyi~\cite{Renyi1961} and Tsallis~\cite{Tsallis1988} entropies together with their relative versions.
On the quantum side, it provides the von Neumann entropy $S(\varrho) = -\tr(\varrho\,\log\varrho)$ and the relative entropy $S(\varrho\|\sigma) = \tr(\varrho\,[\log\varrho-\log\sigma])$, the quantum R\'enyi and Tsallis entropies and their relative versions~\cite{AudenaertDatta2015, Abe2003, Furuichi2004}, the linear entropy~\cite{Zurek1993}, the conditional entropy~\cite{CerfAdami1997} and the mutual information of a bipartition, the entanglement entropy of a pure state, and the relative entropy of coherence~\cite{Baumgratz2014}.
The base of the logarithm is a parameter of every function that involves a logarithm.

The submodule also contains a measure of a different resource: the stabiliser R\'enyi entropy~\cite{Leone2022},
\begin{equation*}
M_{\alpha}(\ket\psi) = \frac{1}{1-\alpha}\,\log\left(\frac{1}{2^{n}}\,\sum_{P} \abs{\bra{\psi}P\ket{\psi}}^{2\alpha}\right) ,
\end{equation*}
where the sum runs over the $4^{n}$ Pauli strings.
$M_{\alpha}$ vanishes if and only if $\ket\psi$ is a stabiliser state, is invariant under Clifford unitaries, and is additive under tensor products, which makes it a convenient measure of ``magic'', \ie of the non-stabiliserness that Clifford circuits cannot produce~\cite{Bravyi2005}.
The implementation obtains all Pauli expectation values with a fast Walsh--Hadamard transform, at a cost of $\mathcal{O}(n\,4^{n})$ operations.

The example below prepares single-qubit $T$-states $T \, H \ket{0}$ on $k \in \{0, 1, 2, 3\}$ qubits of a register of $n = 6$ qubits, applies a random Clifford unitary sampled with \texttt{random\_clifford} (Sec.~\ref{sec:random}), and computes $M_{2}$ before and after, together with the entanglement entropy of half of the register.

\vspace{0.3cm}
\begin{lstlisting}
from qibo import Circuit, gates
from qibo.backends import NumpyBackend
from qibo.quantum_info import (
    entanglement_entropy, random_clifford,
    stabilizer_renyi_entropy as sre)

backend = NumpyBackend()
nqubits = 6
rng = backend.default_rng(3)
# exact value for one T state: log2(4/3)
M_T = backend.log2(4 / 3)
print(f"log2(4/3) = {M_T:.4f}")
for k in range(4):  # k qubits get a T gate
    circuit = Circuit(nqubits)
    circuit.add(gates.H(q) for q in range(k))
    circuit.add(gates.T(q) for q in range(k))
    psi = backend.execute_circuit(
        circuit).state()
    # a random Clifford: magic is unchanged,
    # but the state becomes entangled
    U = random_clifford(nqubits, seed=rng,
                        backend=backend)
    phi = backend.execute_circuit(
        circuit.copy() + U).state()
    S = entanglement_entropy(
        phi, [3, 4, 5], backend=backend)
    M = sre(psi, 2, backend=backend)
    Mc = sre(phi, 2, backend=backend)
    print(f"k={k}: M2={M:.4f} "
          f"{Mc:.4f}  S_A={S:.3f}")
\end{lstlisting}
\begin{lstlisting}[style=output]
log2(4/3) = 0.4150
k=0: M2=0.0000 0.0000  S_A=2.000
k=1: M2=0.4150 0.4150  S_A=2.000
k=2: M2=0.8301 0.8301  S_A=2.601
k=3: M2=1.2451 1.2451  S_A=2.601
\end{lstlisting}
\vspace{0.3cm}

\noindent The output reproduces the additivity $M_{2} = k\,\log_{2}(4/3)$ and shows that the random Clifford entangles the two halves of the register while leaving $M_{2}$ unchanged.

\begin{figure*}[t]
\centering
\includegraphics[width=0.9\textwidth]{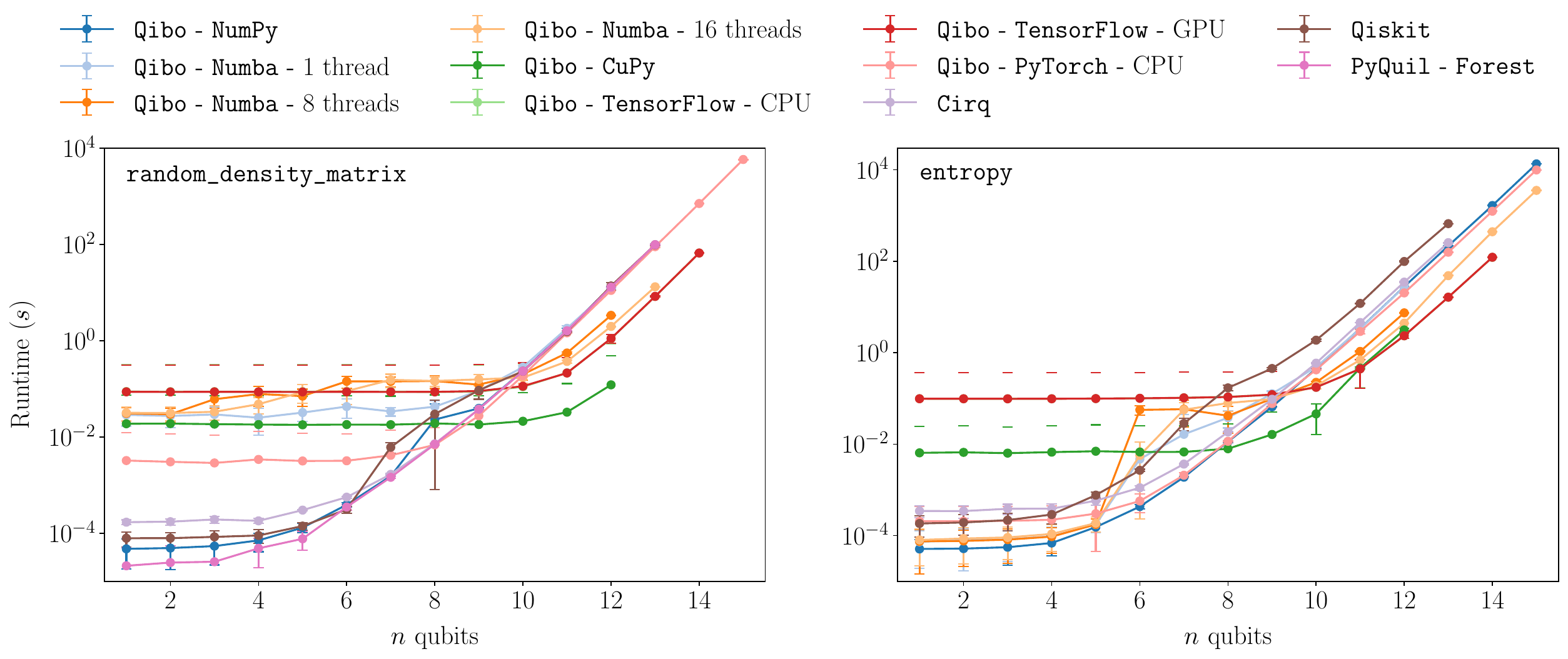}
\caption{\textbf{Runtime of random density matrices and their entropy.}
Average runtime of the generation of a random $n$-qubit density matrix with the Hilbert--Schmidt measure (\emph{left}) and of its von Neumann entropy (\emph{right}), as a function of the number of qubits $n$.
Each point is the mean over $10$ calls; the error bars are the standard deviation.
Isolated caps above some of the curves are the upper error bars; the corresponding lower bars extend below zero and are not shown on the logarithmic scale.}
\label{fig:entropy}
\end{figure*}

The entanglement entropies above involve only small reduced states, whereas the von Neumann entropy of a full $n$-qubit density matrix requires the diagonalisation of a $2^{n}\times 2^{n}$ matrix.
The right panel of Fig.~\ref{fig:entropy} shows the runtime of this computation, which is dominated by that diagonalisation.
For small $n$, the \NumPy backend is the fastest, while the GPU backends carry a constant overhead of several milliseconds for \CuPy and of about $0.1\,$s for \TensorFlow, and pay off only from about $n = 10$.
At $n = 12$, the \NumPy backend is slightly faster than \Cirq and about three times faster than \Qiskit, while the \Numba backend with $16$ threads and the \CuPy and \TensorFlow GPU backends are about six, nine, and twelve times faster than the \NumPy backend, respectively.
With $16$ threads, \Qibo reaches $n = 15$ on the CPU, where a single diagonalisation of a $32768\times 32768$ matrix takes about an hour, and \TensorFlow reaches $n = 14$ on the GPU in about $120\,$s.

\subsection{Entanglement}
\label{sec:entanglement}

The \texttt{entanglement} submodule collects measures of entanglement for states and of the entangling capability of circuits.
For bipartite states, it provides the negativity $\mathcal{N}(\varrho) = (\|\varrho^{T_B}\|_{1}-1)/2$ and the logarithmic negativity $\log\|\varrho^{T_B}\|_{1}$, which are computable for mixed states of any dimension~\cite{VidalWerner2002}, as well as the concurrence and the entanglement of formation~\cite{Wootters1998}, which are currently implemented for pure states with at least one subsystem being a single qubit.
For multipartite pure states, it provides the Meyer--Wallach global entanglement $Q$~\cite{MeyerWallach2002, Brennen2003}, which is proportional to the average linear entropy of the single-qubit reduced states.
At the level of channels and circuits, \texttt{entanglement\_fidelity} returns the fidelity between a bipartite state $\varrho$ and $(\mathcal{E}\otimes\id)(\varrho)$, which, for a pure $\varrho$, is the entanglement fidelity of $\mathcal{E}$ on the reduced state of the first subsystem~\cite{Schumacher1996, NielsenChuang2010}.
By default, $\varrho$ is the maximally entangled state, which purifies the maximally mixed input.
The function \texttt{entangling\_capability} returns the average of $Q$ over states prepared by a parametrised circuit with random parameters~\cite{Sim2019}, which we use in Sec.~\ref{sec:metrics}.

The next snippet compares two instances of different classes of genuinely tripartite-entangled three-qubit states, the GHZ and W states~\cite{Dur2000}, both prepared using \Qibo circuits.
The reduced states are obtained with \texttt{partial\_trace} from the linear-algebra submodule (Sec.~\ref{sec:tools}).

\vspace{0.3cm}
\begin{lstlisting}
import math
from qibo import Circuit, gates
from qibo.backends import NumpyBackend
from qibo.quantum_info import (
    entanglement_entropy, negativity,
    meyer_wallach_entanglement as mw,
    partial_trace, renyi_entropy)

backend = NumpyBackend()
# Build GHZ and W states on 3 qubits
ghz = Circuit(3)
ghz.add([gates.H(0), gates.CNOT(0, 1),
         gates.CNOT(1, 2)])
w = Circuit(3)
theta = 2 * backend.arccos(3**-0.5)
w.add(gates.RY(0, theta))
w.add(gates.RY(1, math.pi / 2)
      .controlled_by(0))
w.add([gates.CNOT(1, 2), gates.CNOT(0, 1),
       gates.X(0)])

for name, circuit in [("GHZ", ghz), ("W", w)]:
    psi = backend.execute_circuit(circuit).state()
    # Reduced states of qubit 0 and pair (0,1)
    rho_0 = partial_trace(psi, [1, 2],
                          backend=backend)
    rho_01 = partial_trace(psi, [2],
                           backend=backend)
    S = entanglement_entropy(psi, [1, 2],
                             backend=backend)
    S2 = backend.real(renyi_entropy(
        rho_0, 2, backend=backend))
    N = abs(negativity(rho_01, [1],
                       backend=backend))
    Q = mw(psi, backend=backend)
    print(f"{name:>3}: S={S:.3f} S2={S2:.3f} "
          f"Q={Q:.3f} N01={N:.3f}")
\end{lstlisting}
\begin{lstlisting}[style=output]
GHZ: S=1.000 S2=1.000 Q=1.000 N01=0.000
  W: S=0.918 S2=0.848 Q=0.889 N01=0.206
\end{lstlisting}
\vspace{0.3cm}

\noindent Each qubit of the GHZ state is maximally entangled with the rest, with entanglement entropy $S = 1$ and R\'enyi-2 entropy $S_{2} = 1$, and the global entanglement is maximal, $Q = 1$, but tracing out one qubit leaves a separable two-qubit state with zero negativity.
The W state is less entangled qubit by qubit ($S = h(1/3) = 0.918$, with $h$ the binary entropy, and $Q = 8/9$), yet any pair of its qubits remains entangled after the third one is lost, with $\mathcal{N} = (\sqrt{5}-1)/6 \approx 0.206$.
This residual pairwise entanglement is a well-known signature that distinguishes the W class from the GHZ class~\cite{Dur2000}.

\subsection{Figures of merit for states and circuits}
\label{sec:metrics}

The \texttt{metrics} submodule provides figures of merit for states, channels, and parametrised circuits, from distances and fidelities between an obtained object and its target to properties of a single object, such as the purity of a state or the quantum Fisher information of a circuit.
We describe those for states and circuits here, and those for channels in Sec.~\ref{sec:channel_metrics}.

For states $\varrho$ and $\sigma$, the module implements the purity $\tr(\varrho^{2})$ and the impurity $1-\tr(\varrho^{2})$, the trace distance $\frac{1}{2}\|\varrho-\sigma\|_{1}$, the Hilbert--Schmidt inner product and distance~\cite{Coles2019}, and the Uhlmann fidelity
\begin{equation*}
F(\varrho,\sigma) = \left(\tr(\sqrt{\sqrt{\varrho}\,\sigma\,\sqrt{\varrho}})\right)^{2} ,
\end{equation*}
which reduces to $\tr(\varrho\,\sigma)$ when one state is pure, or to $|\!\braket{\psi|\phi}\!|^{2}$ when both are pure.
The Bures angle and distance are derived from $F$, and the A-~\cite{Ma2008}, N-~\cite{Mendonca2008,Miszczak2009}, Chen~\cite{Chen2002}, geometric-mean~\cite{Wang2008}, and max-fidelities provide alternative fidelity measures used in the literature~\cite{Liang2019}.
Each function accepts statevectors or density matrices; in functions of two states, both inputs must be of the same kind.

Finally, the submodule contains figures of merit for parametrised circuits: the expressibility, measured as the norm of the difference between the $t$-th moment operators of the circuit and of the Haar measure~\cite{Nakaji2021}, the frame potential~\cite{Gross2007, Liu2022}, and the quantum Fisher information matrix of a parametrised circuit.

The first example uses the state metrics to follow a Bell state through a two-qubit depolarising channel of strength $p$.
The circuit is executed using density matrices on a backend object, which is passed explicitly to every function.

\vspace{0.3cm}
\begin{lstlisting}
from qibo import Circuit, gates
from qibo.quantum_info import (
    fidelity, negativity, purity, trace_distance)
from qibojit.backends import CupyBackend

# GPU backend of Qibojit, passed explicitly
backend = CupyBackend()

def bell(p=0.0):
    circuit = Circuit(2, density_matrix=True)
    circuit.add([gates.H(0), gates.CNOT(0, 1)])
    circuit.add(
        gates.DepolarizingChannel((0, 1), p))
    return backend.execute_circuit(
        circuit).state()

ideal = bell()
for p in [0.0, 0.3, 0.6, 2 / 3, 0.9]:
    rho = bell(p)
    F = fidelity(rho, ideal, backend=backend)
    T = trace_distance(
        rho, ideal, backend=backend)
    P = purity(rho, backend=backend)
    N = negativity(rho, [1], backend=backend)
    print(f"p={p:.2f} F={F:.3f} T={T:.3f} "
          f"P={P:.3f} N={max(N, 0):.3f}")
\end{lstlisting}
\begin{lstlisting}[style=output]
p=0.00 F=1.000 T=0.000 P=1.000 N=0.500
p=0.30 F=0.775 T=0.225 P=0.617 N=0.275
p=0.60 F=0.550 T=0.450 P=0.370 N=0.050
p=0.67 F=0.500 T=0.500 P=0.333 N=0.000
p=0.90 F=0.325 T=0.675 P=0.257 N=0.000
\end{lstlisting}
\vspace{0.3cm}

\noindent The output follows the Werner family $\varrho = (1-p)\,\dyad{\Phi^+} + p\,\id/4$, with $\ket{\Phi^+} = (\ket{00} + \ket{11})/\sqrt{2}$ the Bell state prepared by the circuit, for which $F = 1-3\,p/4$, $T = 3\,p/4$, and the purity is $(1-3\,p/4)^{2} + 3\,p^{2}/16$.
The negativity vanishes at $p = 2/3$, where the state becomes separable~\cite{Peres1996, Horodecki1996} and the fidelity reaches $1/2$, the threshold of the standard fidelity witness.

\begin{figure*}[t]
\centering
\includegraphics[width=0.9\textwidth]{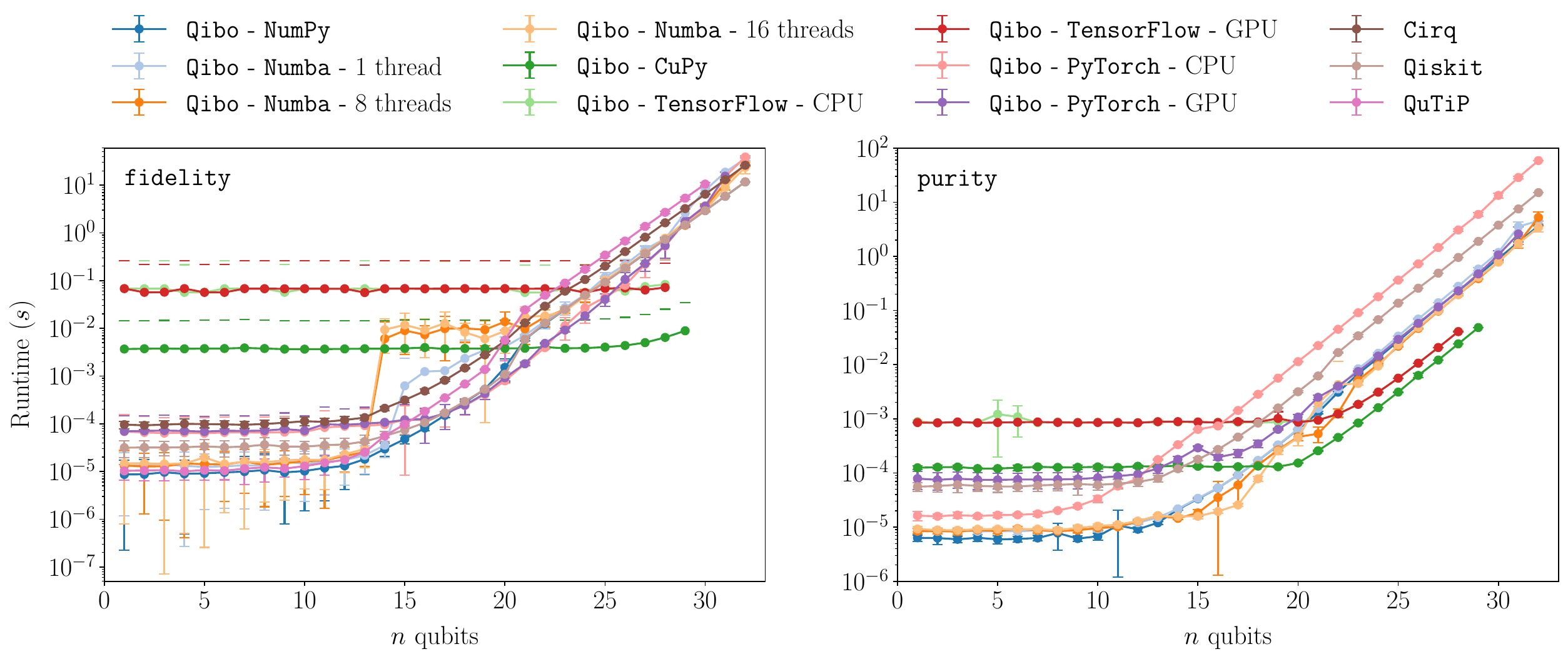}
\caption{\textbf{Runtime of state metrics.}
Average runtime of the fidelity between two random pure $n$-qubit states (\emph{left}) and of the purity of a random pure state (\emph{right}), as a function of the number of qubits $n$.
Each point is the mean over $10$ calls; the error bars are the standard deviation.
Isolated caps above some of the curves are the upper error bars; the corresponding lower bars extend below zero and are not shown on the logarithmic scale.}
\label{fig:metrics}
\end{figure*}

The second example compares a layered ansatz of $\operatorname{RY}$, $\operatorname{RZ}$, and $\operatorname{CZ}$ gates with the Haar measure as the number of layers $L$ grows, using the expressibility and the frame potential for $t = 2$, and the entangling capability defined in Sec.~\ref{sec:entanglement}.

\vspace{0.3cm}
\begin{lstlisting}
from math import factorial
from qibo import Circuit
from qibo.backends import NumpyBackend
from qibo.models.encodings import (
    entangling_layer, phase_encoder)
from qibo.quantum_info import (
    entangling_capability, expressibility,
    frame_potential)

backend = NumpyBackend()

def ansatz(nqubits, layers):
    circuit = Circuit(nqubits)
    for _ in range(layers):
        circuit += phase_encoder(nqubits, "RY")
        circuit += phase_encoder(nqubits, "RZ")
        # CZ gates on neighbouring qubits
        circuit += entangling_layer(
            nqubits, entangling_gate="CZ")
    return circuit

nqubits, t = 2, 2
dims = 2**nqubits
backend.set_seed(7)  # for parameter draws
for L in [1, 2, 4, 8]:
    circuit = ansatz(nqubits, L)
    A = expressibility(circuit, t, samples=500,
                       backend=backend)
    F = frame_potential(circuit, t, samples=60,
                        backend=backend)
    E = entangling_capability(
        circuit, 200, seed=7, backend=backend)
    # Rescale F so that the Haar value is t!
    F *= dims ** (2 * t)
    print(f"L={L} A={A:.4f} F={F:.3f} "
          f"Ent={E:.3f}")
print(f"Haar: A=0, F={factorial(t)}, Ent=0.4")
\end{lstlisting}
\begin{lstlisting}[style=output]
L=1 A=0.1000 F=4.855 Ent=0.268
L=2 A=0.0393 F=2.661 Ent=0.330
L=4 A=0.0235 F=2.189 Ent=0.427
L=8 A=0.0193 F=1.999 Ent=0.398
Haar: A=0, F=2, Ent=0.4
\end{lstlisting}
\vspace{0.3cm}

\noindent For a unitary $2$-design, the frame potential (rescaled here by $d^{2t}$) equals $t! = 2$~\cite{Gross2007}, and the average Meyer--Wallach entanglement of Haar-random two-qubit states is $0.4$~\cite{Sim2019}.
With eight layers, the ansatz reaches both values within statistical error, and its expressibility decreases monotonically with depth, saturating at a value determined by the finite sample size.

Unlike the entropies of Sec.~\ref{sec:entropies}, the fidelity and the purity benchmarked in Fig.~\ref{fig:metrics}, both evaluated on pure states, need no matrix decomposition. Their cost is linear in the dimension, and the comparison mostly reflects the overhead of each implementation.
On the CPU, the \NumPy backend matches \Qiskit for the fidelity (\emph{left}) and is about four times faster for the purity (\emph{right}) at large $n$, while \Cirq and \QuTiP are two to four times slower for the fidelity.
Details of the other implementations that affect this comparison are given in App.~\ref{sec:benchmark_setup}.
On the GPU, the \CuPy backend is about $10$ times faster than the \NumPy backend for purity, while its times for fidelity are not synchronised (App.~\ref{sec:benchmark_setup}).
The \TensorFlow backend incurs a constant overhead of about $60\,$ms for fidelity and $1\,$ms for purity, and only catches up for the largest states.

%%%%%%%%%%%%%%%%%%%%%%%%%%%%%%%%%%%%%%%%%%%%%%%%%%%%%%%
\section{Quantum channels}
\label{sec:channels}
%%%%%%%%%%%%%%%%%%%%%%%%%%%%%%%%%%%%%%%%%%%%%%%%%%%%%%%

We now turn to quantum channels: their representations, their figures of merit, and the more general quantum networks.

\subsection{Representations of quantum channels}
\label{sec:superop}

A quantum channel $\mathcal{E}$, \ie a completely positive and trace-preserving (CPTP) map, can be written down in several equivalent ways, and each is convenient for a different task~\cite{Wood2015, Watrous2018}.
The Kraus representation $\mathcal{E}(\varrho) = \sum_{\alpha} K_{\alpha}\,\varrho\,K_{\alpha}^{\dagger}$ is the natural output of a physical noise model.
The Liouville representation turns the channel into a matrix acting on vectorised density matrices, so that composing channels becomes a matrix product.
The Choi matrix makes complete positivity explicit, since it is positive semidefinite if and only if the map is completely positive~\cite{Choi1975}.
The Pauli--Liouville representation, also known as the Pauli transfer matrix, is real for Hermiticity-preserving maps and is the language of tomography and randomised benchmarking.
The $\chi$ matrix expands the channel as $\mathcal{E}(\varrho) = \sum_{ij}\chi_{ij}\,P_{i}\,\varrho\,P_{j}$ in the Pauli basis.
The Stinespring dilation writes the channel as an isometry followed by a partial trace over an environment~\cite{Stinespring1955}.
For a channel of Kraus rank $r$, \texttt{kraus\_to\_stinespring} returns it as the operator $V = \sum_{\alpha}K_{\alpha}\otimes\ketbra{\alpha}{0}$ on the system and an $r$-dimensional environment initialised in $\ket{0}$.
Moving between them depends on the conventions described below.

The \texttt{superoperator\_transformations} submodule implements all $30$ pairwise conversions among the five of the six representations, plus \texttt{to\_choi}, \texttt{to\_liouville}, \texttt{to\_pauli\_liouville}, \texttt{to\_chi}, and \texttt{to\_stinespring}, which take a \Qibo channel or a matrix (\eg \texttt{gate.matrix()}) and return the desired representation directly.
The equivalent \texttt{to\_kraus} function is an open development.
The vectorisation of an operator $A = \sum_{kl}A_{kl}\,\ketbra{k}{l}$ can be row-wise, $\kket{A} = \sum_{kl}A_{kl}\,\ket{k}\otimes\ket{l}$ (the default), column-wise, $\sum_{kl}A_{kl}\,\ket{l}\otimes\ket{k}$, or system-wise, where the indices of each qubit are kept adjacent.
The order is set by the \texttt{order} argument, which every function of the module that depends on it shares, from the conversions of this submodule to \texttt{random\_quantum\_channel} and the basis functions of Sec.~\ref{sec:tools}.
With row-wise vectorisation, the Liouville matrix of $\mathcal{E}$ is $\sum_{\alpha} K_{\alpha}\otimes K_{\alpha}^*$, and the Choi matrix is $\Lambda = \sum_{\alpha}\kket{K_{\alpha}}\bbra{K_{\alpha}}$, with $\tr(\Lambda) = d$.
The Pauli-based representations can be computed in the normalised or unnormalised Pauli basis, and with any ordering of the single-qubit Pauli matrices, through the \texttt{normalize} and \texttt{pauli\_order} arguments, which are shared in the same way.
For more details on these representations and on the conversions between them, see Ref.~\cite{Wood2015}.

As an example, we compute the Pauli transfer matrix of the thermal relaxation channel of \Qibo, which models amplitude damping with time constant $T_{1}$ and transverse relaxation with coherence time $T_{2} \leq 2 \, T_{1}$, for a gate of duration $t$.

\vspace{0.3cm}
\begin{lstlisting}
from qibo import gates
from qibo.backends import NumpyBackend
from qibo.quantum_info import (
    to_pauli_liouville, to_chi)

backend = NumpyBackend()
t1, t2, t = 50.0, 30.0, 2.0  # microseconds
ch = gates.ThermalRelaxationChannel(
    0, [t1, t2, t])
# PTM in the normalised Pauli basis IXYZ
R = backend.real(to_pauli_liouville(
    ch, normalize=True, backend=backend))
print(backend.round(R, 4))
# decay of <Z> and <X> gives back T1 and T2
print(f"T1 = {-t / backend.log(R[3, 3]):.2f}")
print(f"T2 = {-t / backend.log(R[1, 1]):.2f}")
# chi diagonal: Pauli-twirled error rates
chi = to_chi(ch, normalize=True,
             backend=backend)  # tr(chi) = d
p = backend.real(backend.diag(chi)) / 2
print("p_I, p_X, p_Y, p_Z:",
      backend.round(p, 5))
\end{lstlisting}
\begin{lstlisting}[style=output]
[[1.     0.     0.     0.    ]
 [0.     0.9355 0.     0.    ]
 [0.     0.     0.9355 0.    ]
 [0.0392 0.     0.     0.9608]]
T1 = 50.00
T2 = 30.00
p_I, p_X, p_Y, p_Z: [0.95795 0.0098  0.0098  0.02244]
\end{lstlisting}
\vspace{0.3cm}

\noindent The diagonal of the Pauli transfer matrix recovers the decay times $T_{1}$ and $T_{2}$; its first column shows that the channel is not unital, and the diagonal of the $\chi$ matrix gives the error rates of the Pauli-twirled channel.

\subsection{Figures of merit for channels}
\label{sec:channel_metrics}

For a channel $\mathcal{E}$ and a unitary target channel $\mathcal{U}$ acting on a Hilbert space of dimension $d$, \texttt{process\_fidelity} returns $F_{\mathrm{pro}} = \tr(\mathcal{E}^{\dagger}\,\mathcal{U})/d^{2}$ computed from their superoperators, \texttt{average\_gate\_fidelity} returns $F_{\mathrm{avg}} = (d\,F_{\mathrm{pro}}+1)/(d+1)$~\cite{Horodecki1999,Nielsen2002}, and \texttt{gate\_error} returns $1-F_{\mathrm{avg}}$, while \texttt{process\_infidelity} returns $1-F_{\mathrm{pro}}$.
For a Hermiticity-preserving map $\Phi$, the diamond norm is $\|\Phi\|_{\diamond} = \max_{\varrho}\|(\Phi\otimes\id)(\varrho)\|_{1}$, where the maximum runs over the states $\varrho$ of the system and of a copy of it, $\id$ is the identity map on the copy, and $\|\cdot\|_{1}$ is the trace norm.
The diamond-norm distance $\|\mathcal{E}-\mathcal{U}\|_{\diamond}$ is computed from the row-vectorised Choi matrices by solving the semidefinite program (SDP) of Ref.~\cite{Watrous2013}, a simplification of that of Ref.~\cite{Watrous2009}, with an implementation based on that of \Qiskit~\cite{Qiskit2024}.
Unlike the other metrics, this function is not backend-agnostic: the SDP is solved with \texttt{cvxpy}~\cite{Diamond2016, Agrawal2018} on \NumPy arrays even if a backend is passed, so it runs neither on a GPU nor with automatic differentiation, and a backend-agnostic implementation remains an open development task.

As an example, we build a noisy gate as an $\operatorname{RX}(\pi/3)$ rotation followed by a single-qubit depolarising channel $\varrho\mapsto(1-\lambda)\,\varrho + \lambda\,\id/2$ with $\lambda = 0.1$.
Its Liouville matrix is the product of the Liouville matrices of the two operations.
We then convert it to a Choi matrix, to Kraus operators, and back, and compare the result with the ideal gate.

\vspace{0.3cm}
\begin{lstlisting}
import math
from qibo import gates
from qibo.quantum_info import (
    to_liouville, liouville_to_choi,
    choi_to_kraus, kraus_to_choi,
    process_fidelity, average_gate_fidelity,
    diamond_norm)
from qibojit.backends import NumbaBackend

# multi-threaded CPU backend of Qibojit
backend = NumbaBackend()
lam = 0.1
# noisy gate: depolarising after RX(pi/3)
U = gates.RX(0, math.pi / 3).matrix(backend)
dep = gates.DepolarizingChannel(0, lam)
L_U = to_liouville(U, backend=backend)
L = to_liouville(dep, backend=backend) @ L_U
# Choi -> Kraus -> Choi round trip
J = liouville_to_choi(L, backend=backend)
kraus, _ = choi_to_kraus(J, backend=backend)
J2 = kraus_to_choi([((0,), k) for k in kraus],
                   backend=backend)
err = backend.max(backend.abs(J - J2))
print("Kraus rank:", len(kraus), f"err {err:.1e}")
# metrics vs. analytic depolarising values
F = process_fidelity(L, L_U, backend=backend)
Fa = average_gate_fidelity(L, L_U,
                           backend=backend)
J_U = liouville_to_choi(L_U, backend=backend)
dn = diamond_norm(J, J_U, backend=backend)
print(f"F_pro {F:.6f} {1 - 3 * lam / 4:.6f}")
print(f"F_avg {Fa:.6f} {1 - lam / 2:.6f}")
print(f"||E-U||_dia {dn:.6f} {3 * lam / 2:.6f}")
\end{lstlisting}
\begin{lstlisting}[style=output]
Kraus rank: 4 err 7.8e-16
F_pro 0.925000 0.925000
F_avg 0.950000 0.950000
||E-U||_dia 0.150000 0.150000
\end{lstlisting}
\vspace{0.3cm}

\noindent The round trip Choi~$\to$~Kraus~$\to$~Choi is exact to machine precision and finds four Kraus operators, as expected for a depolarising channel with $\lambda > 0$.
Since all three figures of merit are unchanged when both channels are composed with $\mathcal{U}^{-1}$, they have closed forms, $F_{\mathrm{pro}} = 1-3\,\lambda/4$, $F_{\mathrm{avg}} = 1-\lambda/2$, and $\|\mathcal{E}-\mathcal{U}\|_{\diamond} = 3\,\lambda/2$, and the computed values match them to the printed precision.

\subsection{Quantum networks}
\label{sec:networks}

Channels are a special case of a more general class of objects.
A \emph{quantum network} is a collection of quantum operations connected by quantum systems, possibly with open slots into which other operations can be inserted.
Reference~\cite{Chiribella2009} showed that every such network is described by a single positive operator, its Choi operator, and that connecting two networks corresponds to a \emph{link product} of their Choi operators.
Networks with a definite causal order, called quantum combs, are characterised by linear causality constraints on this operator.
This framework is the natural language for higher-order operations such as supermaps~\cite{Chiribella2008Supermaps}, the characterisation of non-Markovian processes~\cite{Pollock2018}, and the optimisation of quantum protocols~\cite{Chiribella2008Architecture}.

The \texttt{quantum\_networks} submodule implements this framework.
A \texttt{QuantumNetwork} stores the Choi operator together with a \emph{partition}, the dimensions of its systems, and a flag for each system that marks it as an input or an output.
The class records whether the network is pure, \ie given by a single vector or operator, such as a unitary, rather than by its Choi operator, as declared by the user, and provides methods that check whether it is Hermitian and positive semidefinite.
The subclass \texttt{QuantumComb} adds the causality check, and \texttt{QuantumChannel} adds the CPTP and unitality checks and the action of the channel on a state.
\texttt{IdentityChannel} and \texttt{TraceOperation} provide the two elementary networks.
The function \texttt{link\_product} contracts two networks with an \texttt{einsum}-like notation, and the operator \texttt{@} is a shorthand for two common cases, composing two channels and inserting a channel into a comb with one open slot.
The function \texttt{link\_product}, and with it the operator \texttt{@}, is currently implemented only in \NumPy, and its generalisation to other backends is an open development.

In the following example, we build a quantum $2$-comb that applies $\operatorname{RX}(0.7)$, leaves one open slot, and then applies $\operatorname{RY}(1.1)$.
We check that it is causal, plug an amplitude-damping channel into the slot, and compare the resulting channel with the sequential application of the three operations in the Liouville representation.
The \texttt{inverse=True} flag reorders the subsystems of the Choi matrices produced by \texttt{to\_choi}, because the networks store the input system first.

\vspace{0.3cm}
\begin{lstlisting}
from qibo import gates
from qibo.backends import NumpyBackend
from qibo.quantum_info import (
    to_choi, to_liouville, vectorization,
    unvectorization, random_density_matrix,
    QuantumChannel, QuantumComb, link_product)

backend = NumpyBackend()
ops = [gates.RX(0, 0.7).matrix(backend),
       gates.AmplitudeDampingChannel(0, 0.3),
       gates.RY(0, 1.1).matrix(backend)]
n1, nA, n2 = (QuantumChannel.from_operator(
    to_choi(op, backend=backend), (2, 2),
    inverse=True, backend=backend)
    for op in ops)
# 2-comb: RX, then an open slot, then RY
net = link_product("ij,kl->ijkl", n1, n2,
                   backend=backend)
comb = QuantumComb(net.full(), net.partition,
                   backend=backend)
print(comb, "causal:", comb.is_causal())
out = comb @ nA  # plug noise into the slot
ch = QuantumChannel(out.full(), out.partition,
                    backend=backend)
print(out, "CPTP:", ch.is_channel())
rho = random_density_matrix(2, seed=3,
                            backend=backend)
r = vectorization(rho, backend=backend)
for op in ops:  # E3 E2 E1 |rho)
    r = to_liouville(op, backend=backend) @ r
r = unvectorization(r, backend=backend)
diff = backend.max(
    backend.abs(ch.apply(rho) - r))
print(f"comb vs sequential: {diff:.1e}")
\end{lstlisting}
\begin{lstlisting}[style=output]
J[┍2┑, ┕2┙, ┍2┑, ┕2┙] causal: True
J[┍2┑, ┕2┙] CPTP: True
comb vs sequential: 1.1e-16
\end{lstlisting}
\vspace{0.3cm}

\noindent The printed strings show the partition of each network, with the input and output systems marked by different brackets.
Inserting the channel into the comb closes two of its four systems and yields a CPTP map from the input of the first gate to the output of the last, which agrees with the sequential evolution to machine precision.

%%%%%%%%%%%%%%%%%%%%%%%%%%%%%%%%%%%%%%%%%%%%%%%%%%%%%%%
\section{Bases, linear algebra, and utilities}
\label{sec:tools}
%%%%%%%%%%%%%%%%%%%%%%%%%%%%%%%%%%%%%%%%%%%%%%%%%%%%%%%

Three additional submodules provide the building blocks used by the rest of \qinfo and are useful on their own.

\texttt{pauli\_basis} returns the $4^{n}$ Pauli strings on $n$ qubits, optionally normalised, vectorised, and in sparse form, with a user-defined ordering of the single-qubit Pauli matrices.
\texttt{comp\_basis\_to\_pauli} and \texttt{pauli\_to\_comp\_basis} return the unitary change of basis between the vectorised computational basis and the normalised Pauli basis, so that the Pauli decomposition of an operator is a single matrix-vector product.

\texttt{linalg\_operations} contains backend-agnostic versions of the operations that appear in quantum information but are not part of standard array libraries: commutators, anticommutators, double and group commutators, partial traces and partial transposes over arbitrary sets of qubits (the latter also for batches of states), matrix exponentials and logarithms, which can reuse a precomputed eigendecomposition, matrix powers and square roots, and the singular value, Schur, Schmidt, and cosine-sine~\cite{PaigeWei1994} decompositions.
It also provides the Lanczos tridiagonalisation~\cite{Lanczos1950} and a function that computes the Lie closure of a set of generators, \ie the dynamical Lie algebra of a parametrised circuit or a Hamiltonian.
The group commutator $e^{iA}\,e^{iB}\,e^{-iA}\,e^{-iB}$, which approximates $e^{-[A,B]}$ with an error of third order in the norms of $A$ and $B$~\cite{Chen2022}, is the main ingredient of the double-bracket quantum algorithms~\cite{Gluza2024}.

\texttt{utils} groups functions for classical bitstrings and distributions, such as the Hamming weight and distance, the Hellinger distance and fidelity (with an estimate of their shot noise), and the total variation distance, together with the fast Walsh--Hadamard transform, the $t$-th moments of Haar-random states and of states produced by a parametrised circuit, and a function for the decomposition of permutations.

The first example decomposes the Hamiltonian of a periodic three-qubit transverse-field Ising model (TFIM), $H = -\sum_{k}(Z_{k}\, Z_{k+1} + h\, X_{k})$, in the Pauli basis, both with the dense and with the sparse change of basis.

\vspace{0.3cm}
\begin{lstlisting}
from itertools import product
from qibo.backends import NumpyBackend
from qibo.hamiltonians import TFIM
from qibo.quantum_info import (
    comp_basis_to_pauli, vectorization)

backend = NumpyBackend()
nqubits = 3
labels = ["".join(p) for p in product(
    "IXYZ", repeat=nqubits)]
# Pauli coefficients c_k = Tr(P_k H) / 2^n
H = TFIM(nqubits, h=0.5, backend=backend).matrix
U = comp_basis_to_pauli(nqubits, normalize=True,
                        backend=backend)
vH = vectorization(H, backend=backend)
c = U @ vH / backend.sqrt(2**nqubits)
for lab, ck in zip(labels, backend.real(c)):
    if abs(ck) > 1e-12:
        print(lab, f"{ck:+.2f}")
# sparse U: 2^n nonzeros per Pauli row
val, idx = comp_basis_to_pauli(
    nqubits, normalize=True, sparse=True,
    backend=backend)
cs = backend.sum(val * vH[idx], 1)
print(backend.allclose(
    c, cs / backend.sqrt(2**nqubits)))
\end{lstlisting}
\begin{lstlisting}[style=output]
IIX -0.50
IXI -0.50
IZZ -1.00
XII -0.50
ZIZ -1.00
ZZI -1.00
True
\end{lstlisting}
\vspace{0.3cm}

\noindent Only the six expected Pauli strings appear, with coefficients $-1$ for the three $ZZ$ bonds and $-h = -0.5$ for the three transverse fields.
The sparse change of basis stores $2^{n}$ non-zero entries per Pauli string instead of $4^{n}$, and gives the same coefficients.

The dynamical Lie algebra (DLA) generated by the terms of a parametrised circuit determines whether the circuit can reach every unitary and, through the theory of Refs.~\cite{Larocca2022, Ragone2024}, together with the initial state and the measured observable, whether its gradients vanish exponentially with the number of qubits.
The second example computes the DLA of the generators of an open-chain TFIM ansatz, with and without an additional local $Z$ field.

\vspace{0.3cm}
\begin{lstlisting}
from qibo.backends import NumpyBackend
from qibo.quantum_info import lie_closure

backend = NumpyBackend()

def loc(nqubits, P):  # P on every site / bond
    k = len(P)
    return ["I" * i + P + "I" * (nqubits - k - i)
            for i in range(nqubits - k + 1)]

print(" n  TFIM  n(2n-1)  TFIM+Z  4^n-1")
for nqubits in range(2, 7):
    # generators of an open-chain TFIM ansatz
    tfim = loc(nqubits, "ZZ") + loc(nqubits, "X")
    d1 = len(lie_closure(
        tfim, backend=backend))
    # add a local Z field on every site
    d2 = len(lie_closure(
        tfim + loc(nqubits, "Z"),
        backend=backend))
    print(f"{nqubits:2d} {d1:5d}"
          f" {nqubits * (2 * nqubits - 1):8d}"
          f" {d2:7d} {4**nqubits - 1:6d}")
\end{lstlisting}
\begin{lstlisting}[style=output]
 n  TFIM  n(2n-1)  TFIM+Z  4^n-1
 2     6        6      15     15
 3    15       15      63     63
 4    28       28     255    255
 5    45       45    1023   1023
 6    66       66    4095   4095
\end{lstlisting}
\vspace{0.3cm}

\noindent The TFIM generators close into a DLA of dimension $n\,(2\,n-1)$, the dimension of $\mathfrak{so}(2\,n)$, which reflects the free-fermion structure of the model~\cite{Wiersema2024}.
Adding a local $Z$ field on every site breaks this structure, and the DLA becomes $\mathfrak{su}(2^{n})$, of dimension $4^{n}-1$.
When the generators are Pauli strings, \texttt{lie\_closure} works with their exact symplectic representation~\cite{Aaronson2004}, and no $2^{n}\times 2^{n}$ matrix is ever built.

\begin{figure}[t]
\centering
\includegraphics[width=\columnwidth]{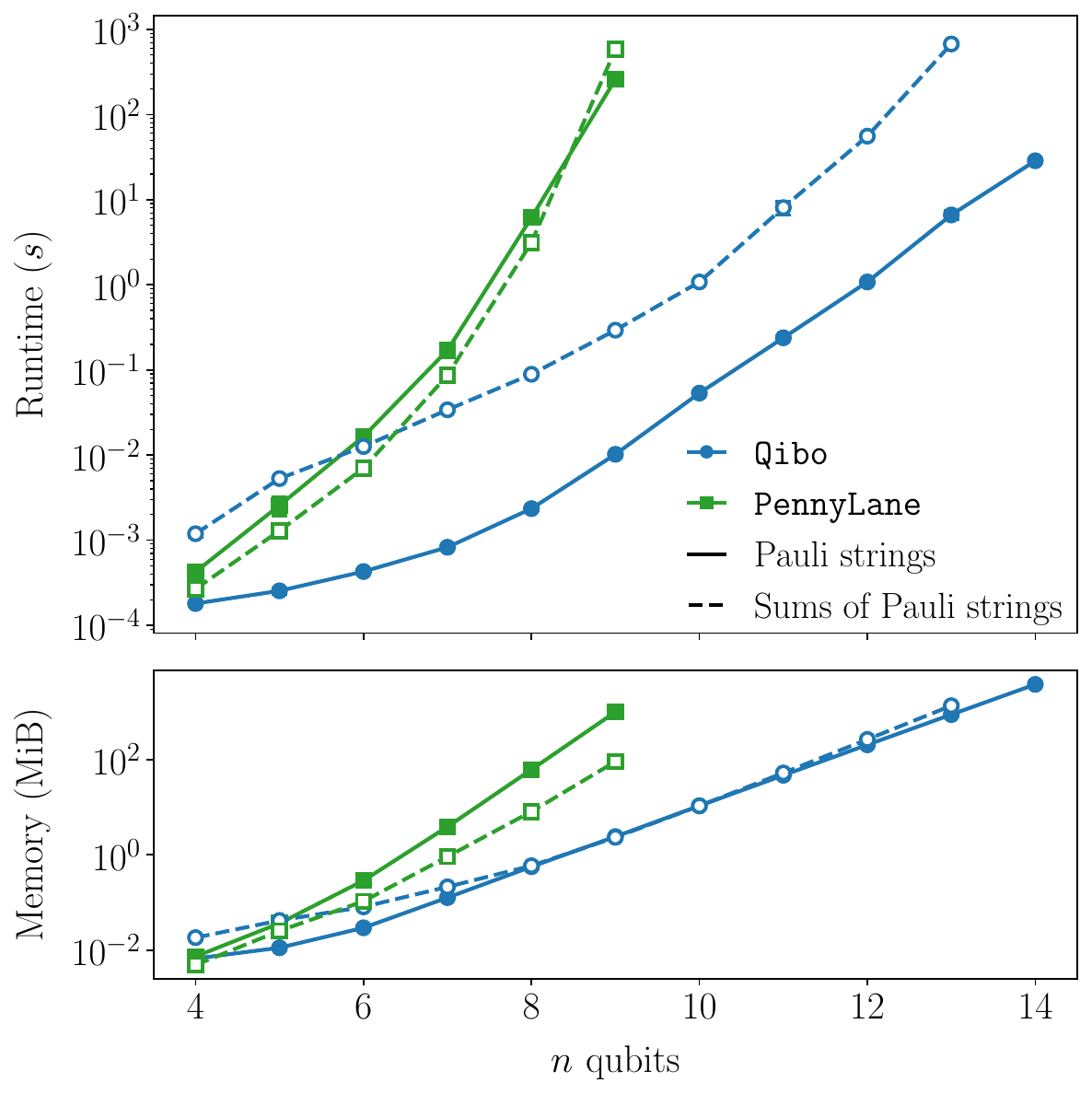}
\caption{\textbf{Runtime and memory of the Lie closure.}
Runtime (\emph{top}) and peak memory (\emph{bottom}) of the computation of the dynamical Lie algebra generated by the folded XXZ model as a function of the number of qubits $n$.
Solid lines and filled markers: generators given as the $4\,(n-3)$ Pauli strings of the Hamiltonian.
Dashed lines and open markers: generators given as the $n-3$ local terms, each a sum of four Pauli strings.
Each point is the mean over $3$ runs ($1$ run for points above $120\,$s), each in a fresh process on a single thread; the error bars, the standard error of the mean, are smaller than the markers.
The memory is the peak allocation during the call and is identical in all runs.
Computations were stopped after one hour of runtime.
Versions: \Qibo~\texttt{0.3.6} and \PennyLane~\texttt{0.45.1}, on an Intel Core i9-12900H with $64\,$GB of RAM, unlike the other benchmarks (Table~\ref{tab:libraries}).}
\label{fig:lie}
\end{figure}

We validated \texttt{lie\_closure} against the closed-form classification of Ref.~\cite{Wiersema2024} (App.~\ref{sec:lie_validation}).
An explicit basis of the DLA is also the input of Lie-algebraic simulation~\cite{Goh2025}, which evolves observables in the adjoint representation of the DLA and has recently been extended beyond free fermions~\cite{Barligea2026}.
Figure~\ref{fig:lie} compares \texttt{lie\_closure} with the implementation of \PennyLane~\cite{Pennylane2022} (\texttt{qml.lie\_closure} with \texttt{pauli=True}), which also returns an explicit basis of the DLA.
The generators are taken from the folded XXZ model~\cite{Zadnik2021}, in the form implemented in \texttt{qibo.hamiltonians.FoldedXXZ}~\cite{Ruiz2025},
\begin{equation*}
H = -\frac{1}{8}\, \sum_{j=0}^{n-4} \left(1 + Z_{j}\, Z_{j+3}\right)\, \left(X_{j+1}\, X_{j+2} + Y_{j+1}\, Y_{j+2}\right) .
\end{equation*}
First, the generators are the $4\,(n-3)$ Pauli strings of $H$ (solid lines in Fig.~\ref{fig:lie}), whose DLA grows exponentially, to dimension $8\,384\,512$ at $n = 14$.
\Qibo computes it in $29\,$s, while \PennyLane exceeds the time limit of one hour already at $n = 10$; at $n = 9$, the two take $10\,$ms and $259\,$s, respectively.

Second, each generator is one local term $h_{j}$ of $H$, a sum of four Pauli strings (dashed lines).
The DLA is smaller, but its elements are combinations of many Pauli strings, which makes each commutator more expensive.
\PennyLane is faster for $n \leq 6$, where both libraries need less than $15\,$ms, \Qibo is $2000$ times faster at $n = 9$, and only \Qibo reaches $n = 13$, in $673\,$s.

The last example combines several routines of the module to study a quench in the critical TFIM ($h = 1$) on a ring of $8$ qubits.
Starting from $\ket{0}^{\otimes 8}$, we compute the time-evolved state with \texttt{matrix\_exponentiation} from a precomputed eigendecomposition of $H$, evaluate the half-chain entanglement entropy with \texttt{entanglement\_entropy}, and finally estimate the ground-state energy with a few Lanczos steps.

\vspace{0.3cm}
\begin{lstlisting}
from qibo.backends import NumpyBackend
from qibo.hamiltonians import TFIM
from qibo.quantum_info import (
    entanglement_entropy, lanczos,
    matrix_exponentiation)

backend = NumpyBackend()
nqubits = 8
# critical, PBC
H = TFIM(nqubits, h=1.0, backend=backend).matrix
E, V = backend.eigh(H)
psi0 = backend.zeros(2**nqubits)  # complex128
psi0[0] = 1.0  # quench from |0...0>
B = list(range(nqubits // 2, nqubits))
for t in (0.5, 1.0, 2.0, 4.0):
    U = matrix_exponentiation(  # via eigh
        H, -1j * t, V, E, backend=backend)
    psi = U @ psi0
    # half-chain entanglement entropy
    S = entanglement_entropy(
        psi, B, backend=backend)
    print(f"t={t}: S={S:.4f}")
# Krylov ground-state energy, m << 2^n
for m in (5, 10, 20):
    T, Q = lanczos(H, steps=m, seed=1,
                   backend=backend)
    e0 = backend.eigvalsh(T)[0]
    print(f"m={m}: E0 err {e0 - E[0]:.1e}")
\end{lstlisting}
\begin{lstlisting}[style=output]
t=0.5: S=0.2004
t=1.0: S=1.2025
t=2.0: S=1.8860
t=4.0: S=1.2565
m=5: E0 err 6.8e-01
m=10: E0 err 6.6e-02
m=20: E0 err 1.9e-05
\end{lstlisting}
\vspace{0.3cm}

\noindent The entropy first grows after the quench and then decreases again, as expected for a small system with recurrences.
The Lanczos estimate of the ground-state energy converges quickly: $20$ steps in a Hilbert space of dimension $256$ yield an error of $2\times10^{-5}$.
The function \texttt{lanczos} re-orthogonalises the Krylov vectors only when the iteration breaks down, so for many steps their orthogonality degrades, and spurious copies of eigenvalues can appear.

%%%%%%%%%%%%%%%%%%%%%%%%%%%%%%%%%%%%%%%%%%%%%%%%%%%%%%%
\section{Specialised simulators}
\label{sec:simulators}
%%%%%%%%%%%%%%%%%%%%%%%%%%%%%%%%%%%%%%%%%%%%%%%%%%%%%%%

Two simulators of \Qibo are built around the module: the \texttt{CliffordBackend} for stabiliser circuits and the \texttt{HammingWeightBackend} for circuits that preserve the Hamming weight, whose results are the \texttt{Clifford} and \texttt{HammingWeightResult} objects of \qinfo.

\subsection{Stabiliser simulation}
\label{sec:clifford}

Circuits consisting solely of Clifford gates (Hadamard, phase, and CNOT), acting on stabiliser states and followed by Pauli measurements, can be efficiently simulated on a classical computer~\cite{Gottesman1998}.
An $n$-qubit stabiliser state is the unique state stabilised by $n$ commuting Pauli operators, and a Clifford gate maps Pauli operators to Pauli operators, so it suffices to track how the $n$ generators change.
Aaronson and Gottesman showed how to do this with a binary \emph{tableau} that stores the generators of the stabiliser group together with the destabilisers, so that every gate costs $\mathcal{O}(n)$ and every measurement $\mathcal{O}(n^{2})$ bit operations~\cite{Aaronson2004}.
Clifford circuits are central to quantum error correction~\cite{Gottesman1997}, randomised benchmarking~\cite{Knill2008}, and classical shadows~\cite{Huang2020}, and they provide classically tractable training sets for learning-based error mitigation~\cite{Czarnik2021}.
\Qibo implements this algorithm in the \texttt{CliffordBackend}, and the \texttt{clifford} submodule of \qinfo defines the \texttt{Clifford} object that holds its results.
The tableau of $n$ qubits is a $(2\,n+1)\times(2\,n+1)$ binary matrix whose rows are the $n$ destabilisers, the $n$ stabilisers, and one scratch row, and whose columns are the $X$ and $Z$ parts of each Pauli string plus a sign.
The backend applies gates as bitwise operations on the columns of this matrix.
With the \NumPy engine, the tableau is packed into bytes during execution, so that each machine operation acts on eight rows at once, while the \Numba and \CuPy engines of \Qibojit provide compiled CPU and GPU kernels.
A fourth engine delegates the evolution of the tableau to \Stim~\cite{Gidney2021}.
Measurements follow the rules of Ref.~\cite{Aaronson2004}, and \texttt{Unitary} gates that happen to be Clifford are handled with the formalism of Ref.~\cite{DehaeneDeMoor2003}.

The \texttt{Clifford} object exposes the generators of the stabiliser and destabiliser groups as Pauli strings with their signs, the full stabiliser group and the density matrix of the state (both for small $n$), as well as the measurement samples, frequencies, and probabilities, in the same way as the result of any other \Qibo simulation.
A \texttt{Clifford} can be created from a circuit with \texttt{Clifford.from\_circuit}, and it can be turned back into a circuit with \texttt{to\_circuit}, which synthesises an equivalent circuit with the Gaussian-elimination algorithm of Ref.~\cite{Aaronson2004} or, for $n \leq 3$, with the CNOT-optimal decomposition of Ref.~\cite{Bravyi2021}.

The first example prepares a GHZ state on $1000$ qubits, a state whose statevector would have $2^{1000}$ amplitudes, and samples three of its qubits.

\vspace{0.3cm}
\begin{lstlisting}
from qibo import gates
from qibo.backends import CliffordBackend
from qibo.models.encodings import ghz_state

nqubits = 1000  # a statevector would need 2^1000
circuit = ghz_state(nqubits)  # H + CNOT chain
circuit.add(
    gates.M(0, nqubits // 2, nqubits - 1))

backend = CliffordBackend("numpy")
backend.set_seed(42)
res = backend.execute_circuit(
    circuit, nshots=200)
# (2n+1) x (2n+1) binary tableau, uint8
print(res.symplectic_matrix.shape)
gens, signs = res.generators()
stab = gens[nqubits:]  # rows n..2n-1: stabilizers
print(stab[0][:5], stab[1][:5], stab[-1][-5:])
# all stabiliser signs are +1
print(int(backend.min(signs[nqubits:])))
print(res.frequencies())
print(res.probabilities([0, nqubits - 1]))
\end{lstlisting}
\begin{lstlisting}[style=output]
(2001, 2001)
XXXXX ZZIII IIIZZ
1
Counter({'000': 100, '111': 100})
[0.5 0.  0.  0.5]
\end{lstlisting}
\vspace{0.3cm}

\noindent The stabilisers can be read directly from the tableau: $X^{\otimes n}$ and the nearest-neighbour $Z_{i} \, Z_{i+1}$, all with sign $+1$.
The samples show the perfect correlations of the GHZ state, with only the outcomes $000$ and $111$.

The second example shows the compilation in the other direction.
We build a $100$-qubit circuit with $1000$ layers of single-qubit gates drawn at random from $\{H, S, S^{\dagger}, X\}$ and CNOT ladders, similar to the circuits of the benchmark below, compute its tableau with two different engines, and synthesise a new circuit from it.

\vspace{0.3cm}
\begin{lstlisting}
from time import perf_counter
from qibo import Circuit, gates
from qibo.backends import NumpyBackend
from qibo.quantum_info import Clifford

backend = NumpyBackend()
nqubits, depth = 100, 1000
rng = backend.default_rng(42)
G1 = [gates.H, gates.S, gates.SDG, gates.X]
# single-qubit layers and CNOT ladders
circuit = Circuit(nqubits)
for _ in range(depth):
    ks = rng.integers(0, len(G1), nqubits)
    circuit.add(G1[k](q)
                for q, k in enumerate(ks))
    circuit.add(gates.CNOT(q, q + 1)
                for q in range(nqubits - 1))

tab = {}
for eng in ["numpy", "stim"]:
    t0 = perf_counter()
    cl = Clifford.from_circuit(
        circuit, platform=eng)
    tab[eng] = cl.symplectic_matrix
    print(f"{eng}: {perf_counter() - t0:.2f} s")
print(backend.array_equal(tab["numpy"],
                          tab["stim"]))
# resynthesize (Aaronson-Gottesman 2004)
new = cl.to_circuit(algorithm="AG04")
print(circuit.ngates, "->", new.ngates)
cl2 = Clifford.from_circuit(new, platform="numpy")
same = cl2.symplectic_matrix == tab["numpy"]
print(backend.all(same))
\end{lstlisting}
\begin{lstlisting}[style=output]
numpy: 0.73 s
stim: 3.94 s
True
199000 -> 10336
True
\end{lstlisting}
\vspace{0.3cm}

\noindent The \NumPy and \Stim engines produce identical tableaux.
The resynthesised circuit implements the same Clifford operation, signs included, with $10336$ gates instead of $199000$.
Since the synthesis returns $\mathcal{O}(n^{2})$ gates for any $n$-qubit Clifford, the size of the synthesised circuit is bounded independently of the depth of the original one, which makes \texttt{to\_circuit} a simple way to compress deep Clifford circuits.
In this example, the \Stim engine is slower than the \NumPy one because the circuit is translated into \Stim's format, gate-by-gate.

\begin{figure}[!t]
\centering
\includegraphics[width=\columnwidth]{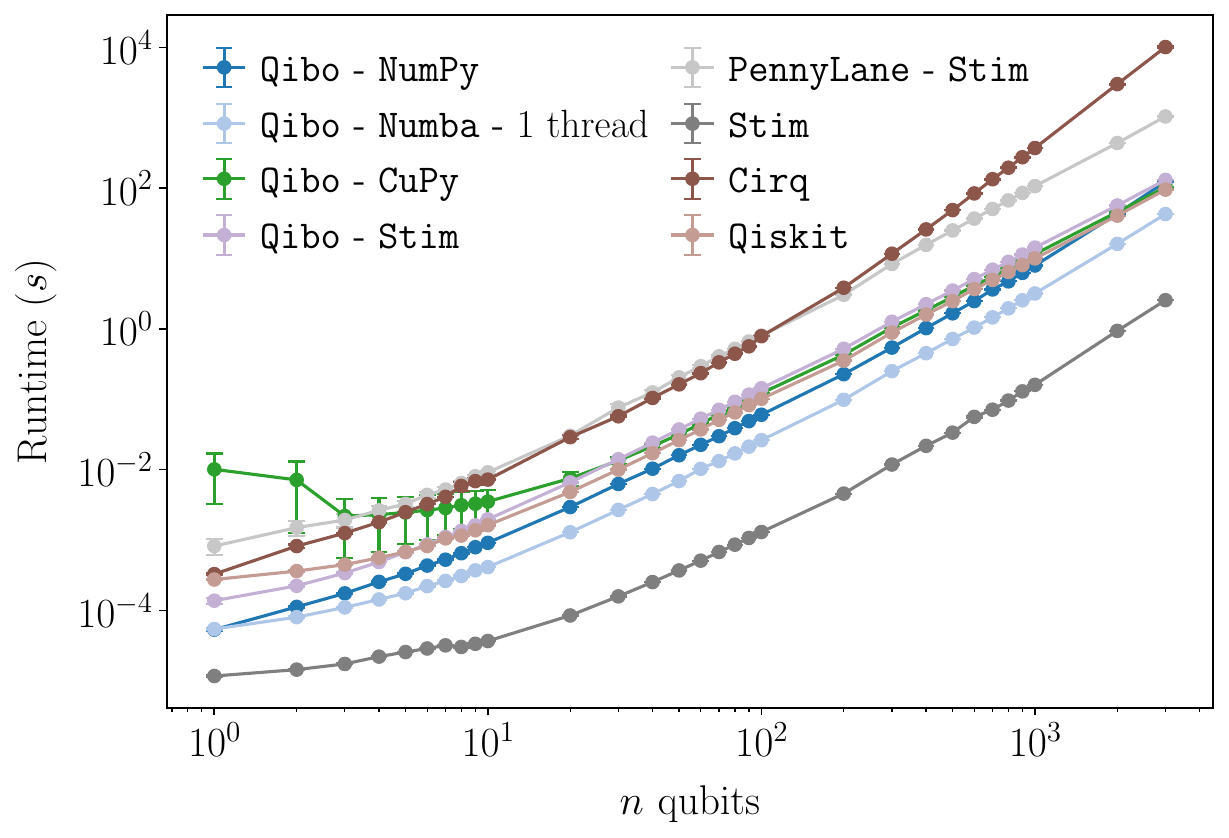}
\caption{\textbf{Runtime of random Clifford circuits.}
Average runtime of the execution of random $n$-qubit Clifford operators, sampled with \texttt{random\_clifford}, as a function of the number of qubits $n$, on the \texttt{CliffordBackend} of \Qibo with different engines and on other libraries.
No measurements are performed.
Average over $100$ circuits for $n \leq 200$, and over $10$ circuits for larger $n$ and for \PennyLane.
}
\label{fig:clifford_qubits}
\end{figure}

We benchmark the backend on two families of circuits.
In the first, we apply random $n$-qubit Clifford operators sampled using \texttt{random\_clifford} up to $3000$ qubits.
Figure~\ref{fig:clifford_qubits} shows that the \Numba engine is the fastest \Qibo option: for $n = 3000$ it takes $43\,$s, compared with $95\,$s for \Qiskit, $1.0\times10^3\,$s for \PennyLane, and $1.0\times10^4\,$s for \Cirq.
\Stim, which is a dedicated and highly optimised stabiliser simulator, is about $17$ times faster still.
The \Qibo engine built on \Stim is slower than plain \Stim because it includes translating the circuit and converting the tableau back to \Qibo's format, an overhead we aim to reduce (Sec.~\ref{sec:conclusion}).
The configuration of the other libraries is described in App.~\ref{sec:benchmark_setup}.

\begin{figure}[t]
\centering
\includegraphics[width=\columnwidth]{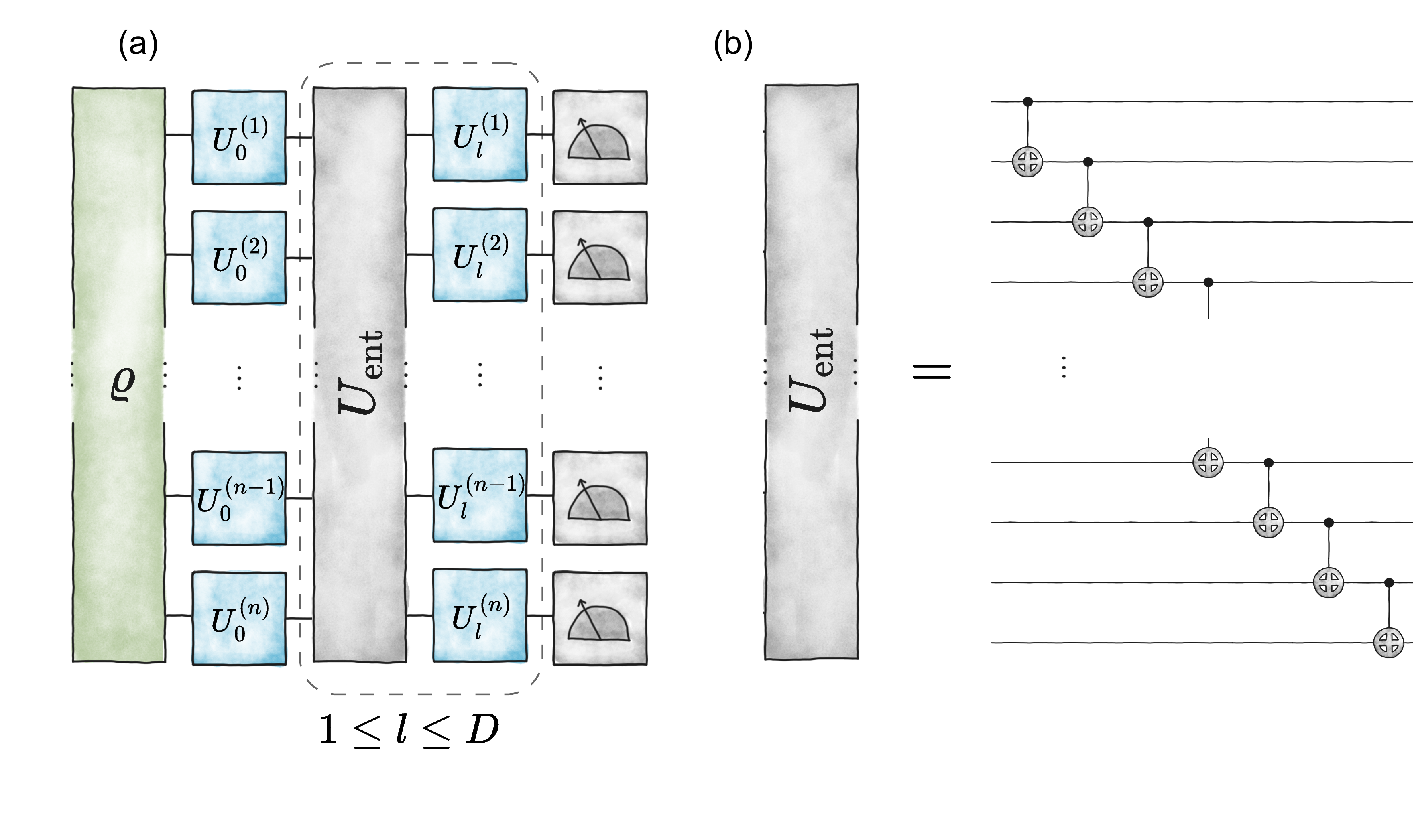}
\caption{\textbf{Circuits of the depth benchmark.}
(\emph{a}) An initial stabiliser state $\varrho$ is followed by a layer of $n$ single-qubit Clifford gates $U_{0}^{(i)}$ and by $D$ blocks $1 \leq l \leq D$, each made of an entangling operation $U_{\text{ent}}$ and another layer of single-qubit Clifford gates $U_{l}^{(i)}$; a computational-basis measurement can optionally be added.
(\emph{b}) The entangling operation is a ladder of CNOT gates.}
\label{fig:circuit_depth}
\end{figure}

\begin{figure*}[t]
\centering
\includegraphics[width=0.95\textwidth]{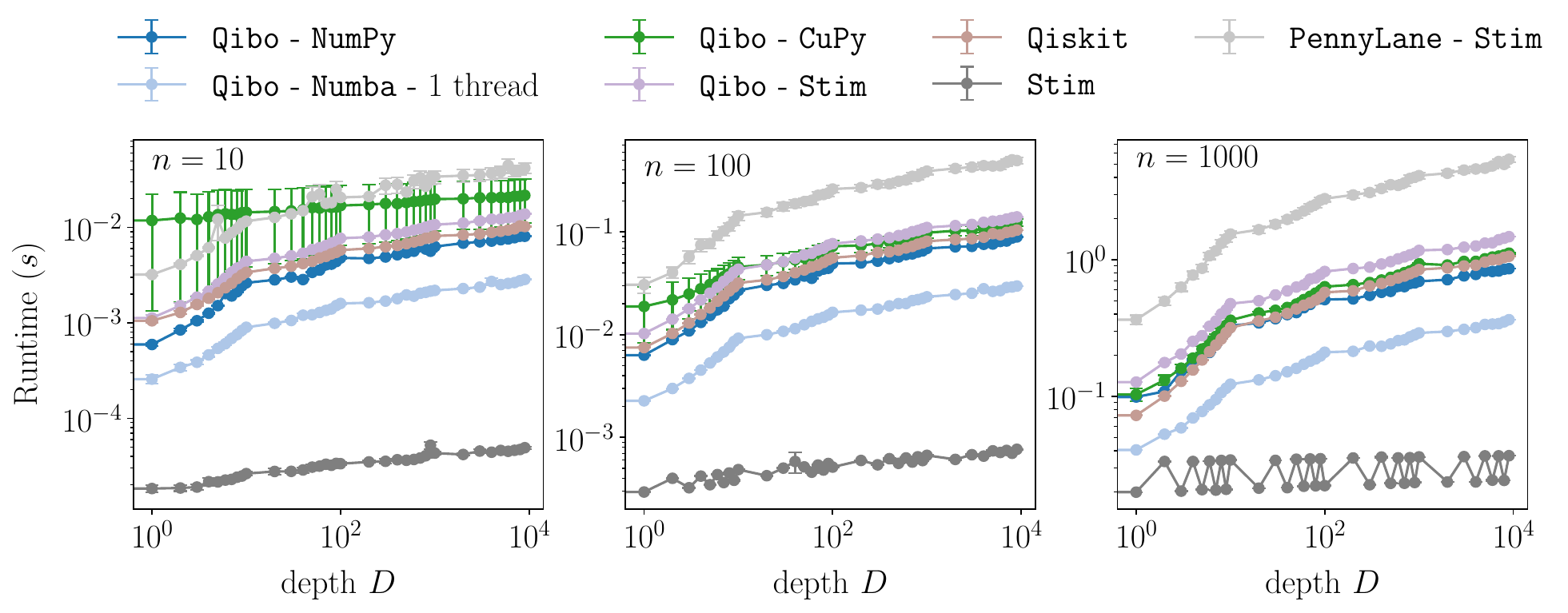}
\caption{\textbf{Runtime of Clifford circuits as a function of depth.}
Average runtime of the circuits of Fig.~\ref{fig:circuit_depth} as a function of the depth label, which differs from the number of blocks $D$ (see App.~\ref{sec:benchmark_setup}), for $n = 10$ (\emph{left}), $100$ (\emph{centre}), and $1000$ (\emph{right}) qubits.
Each point is the mean over $20$ executions of the same circuit; the error bars are the standard error of the mean.}
\label{fig:clifford_depth}
\end{figure*}

In the second family, sketched in Fig.~\ref{fig:circuit_depth}, a layer of single-qubit Clifford gates is followed by $D$ blocks, each made of a CNOT ladder and another layer of single-qubit Cliffords.
Figure~\ref{fig:clifford_depth} shows the runtime as a function of the depth label described in App.~\ref{sec:benchmark_setup} for $n = 10$, $100$, and $1000$.
The ordering of the libraries is the same as in the previous figure, and the gap between \Qibo and \Stim narrows as $n$ grows: for $n = 1000$, both \Stim and the \Numba engine run the shallowest circuits in a few tens of milliseconds.

\subsection{Fixed-Hamming-weight simulation}
\label{sec:hamming}

Many circuits of practical interest conserve the number of excitations.
Gates such as Givens rotations, reconfigurable beam splitters (RBS), $i$SWAP, and fSim~\cite{Foxen2020} act non-trivially only between $\ket{01}$ and $\ket{10}$ and at most add phases to $\ket{00}$ and $\ket{11}$, so they never change the Hamming weight of a computational basis state.
Circuits built from them appear in the simulation of fermionic and spin systems with a conserved particle number or magnetisation~\cite{Kivlichan2018}, in Hamming-weight-preserving ansatze for variational algorithms~\cite{Gard2020} and quantum machine learning~\cite{Monbroussou2025}, and in data encoders that load a classical vector into the amplitudes of the weight-$k$ subspace~\cite{Farias2025}.
If the input state has Hamming weight $k$, the state of such a circuit remains in a subspace of dimension $\binom{n}{k}$, which for fixed $k$ grows only polynomially, as $n^k/k!$, instead of $2^{n}$.

\Qibo exploits this structure through the \texttt{HammingWeightBackend}.
The backend is built on top of the \NumPy, \Numba, or \CuPy backends, or of the \TensorFlow and \PyTorch backends of \Qiboml, and it stores only the $\binom{n}{k}$ amplitudes of the state, ordered lexicographically by bitstring.
It accepts every gate of \Qibo that preserves the Hamming weight, listed in App.~\ref{sec:hw_gates}, and raises an error for any other gate, for channels, and for density matrices.
Each gate is applied by updating the pairs of amplitudes that it mixes, whose indices in the compressed state are computed once and cached, so that repeated executions of circuits with the same structure are faster than the first one.
The result of an execution is a \texttt{HammingWeightResult}, defined in the \texttt{hamming\_weight} submodule of \qinfo.
It behaves like the result of any other \Qibo simulation: it returns the compressed state, the full $2^{n}$-dimensional state when this fits in memory, a symbolic representation in Dirac notation, and measurement probabilities, samples, and frequencies.

In the example below, we load a random real vector of dimension $\binom{30}{4} = 27405$ into the weight-$4$ subspace of $30$ qubits with the encoder of Ref.~\cite{Farias2025}, which uses $d-1$ RBS gates for $d$ amplitudes.

\vspace{0.3cm}
\begin{lstlisting}
from math import comb
from time import perf_counter
from qibo.backends import HammingWeightBackend
from qibo.models import encodings

backend = HammingWeightBackend("numpy")
backend.set_dtype("float64")  # real data
nqubits, k = 30, 4
d = comb(nqubits, k)  # weight-k subspace size
print(f"dim {d} vs 2^{nqubits} = {2**nqubits}")
x = backend.default_rng(42).standard_normal(d)
x /= backend.vector_norm(x)

circuit = encodings.hamming_weight_encoder(
    nqubits, k, data=x, full_hwp=True,
    backend=backend)
print(circuit.ngates, "gates:",
      circuit.gate_names)
for run in ("1st (builds cache)", "2nd"):
    t0 = perf_counter()
    res = backend.execute_circuit(
        circuit, weight=k)
    print(f"{run}: {perf_counter() - t0:.2f} s")
psi = res.state()  # lexicographic weight-k basis
print(f"{psi.nbytes / 2**10:.0f} KB vs "
      f"{8 * 2**nqubits / 2**30:.0f} GB (dense)")
err = backend.max(backend.abs(psi - x))
print(f"err {err:.1e}")
print(res.symbolic(decimals=3, max_terms=1))
\end{lstlisting}
\begin{lstlisting}[style=output]
dim 27405 vs 2^30 = 1073741824
27404 gates: Counter({'rbs': 27404})
1st (builds cache): 4.63 s
2nd: 0.26 s
214 KB vs 8 GB (dense)
err 3.3e-16
0.002|000000000000000000000000001111> + ...
\end{lstlisting}
\vspace{0.3cm}

\noindent The compressed state takes $214\,$KB instead of the $8\,$GB required by a dense real statevector for $30$ qubits, and the encoded amplitudes match the data to machine precision.
The second execution reuses the cached indices and is more than ten times faster than the first.

The backend is not restricted to encoders.
The next snippet appends a layer of Givens rotations and CZ gates to the encoder on $12$ qubits, checks the result against the dense \NumPy backend, and samples three of the qubits.

\vspace{0.3cm}
\begin{lstlisting}
from qibo import gates
from qibo.backends import (
    HammingWeightBackend, NumpyBackend)
from qibo.models import encodings as enc

dense = NumpyBackend()
hw = HammingWeightBackend("numpy")
nqubits, k = 12, 4
x = dense.default_rng(42).normal(size=495)
x /= dense.vector_norm(x)  # C(12, 4) = 495
def build(hwp):  # encoder + extra HWP layer
    circuit = enc.hamming_weight_encoder(
        nqubits, k, x, full_hwp=hwp,
        backend=dense)
    circuit.add(gates.GIVENS(q, q + 1, 0.3)
                for q in range(nqubits - 1))
    circuit.add(gates.CZ(q, q + 1)
                for q in (0, 2, 4))
    return circuit

hw.set_seed(42)
circuit = build(True)
circuit.add(gates.M(0, 1, 2))  # sample 3 qubits
res = hw.execute_circuit(circuit, weight=k,
                         nshots=10**4)
# full_hwp=False adds X gates: |0..0> -> weight k
psi = dense.execute_circuit(build(False)).state()
err = dense.max(dense.abs(
    res.full_state() - psi))
print(f"deviation from dense: {err:.1e}")
print(res.probabilities())  # 10^4 shots
psi = dense.reshape(psi, (8, -1))
p = dense.abs(psi) ** 2  # exact
print(dense.round(dense.sum(p, 1), 4))
\end{lstlisting}
\begin{lstlisting}[style=output]
deviation from dense: 2.8e-17
[0.1884 0.1818 0.2133 0.0739 0.1891 0.0569 0.0868 0.0098]
[0.1846 0.1804 0.2089 0.0738 0.1929 0.0587 0.0889 0.0118]
\end{lstlisting}
\vspace{0.3cm}

\noindent The two simulations agree to machine precision, and the frequencies from $10^4$ shots reproduce the exact marginal distribution of the three qubits within the expected statistical fluctuations.

\begin{figure*}[t]
\centering
\includegraphics[width=0.95\textwidth]{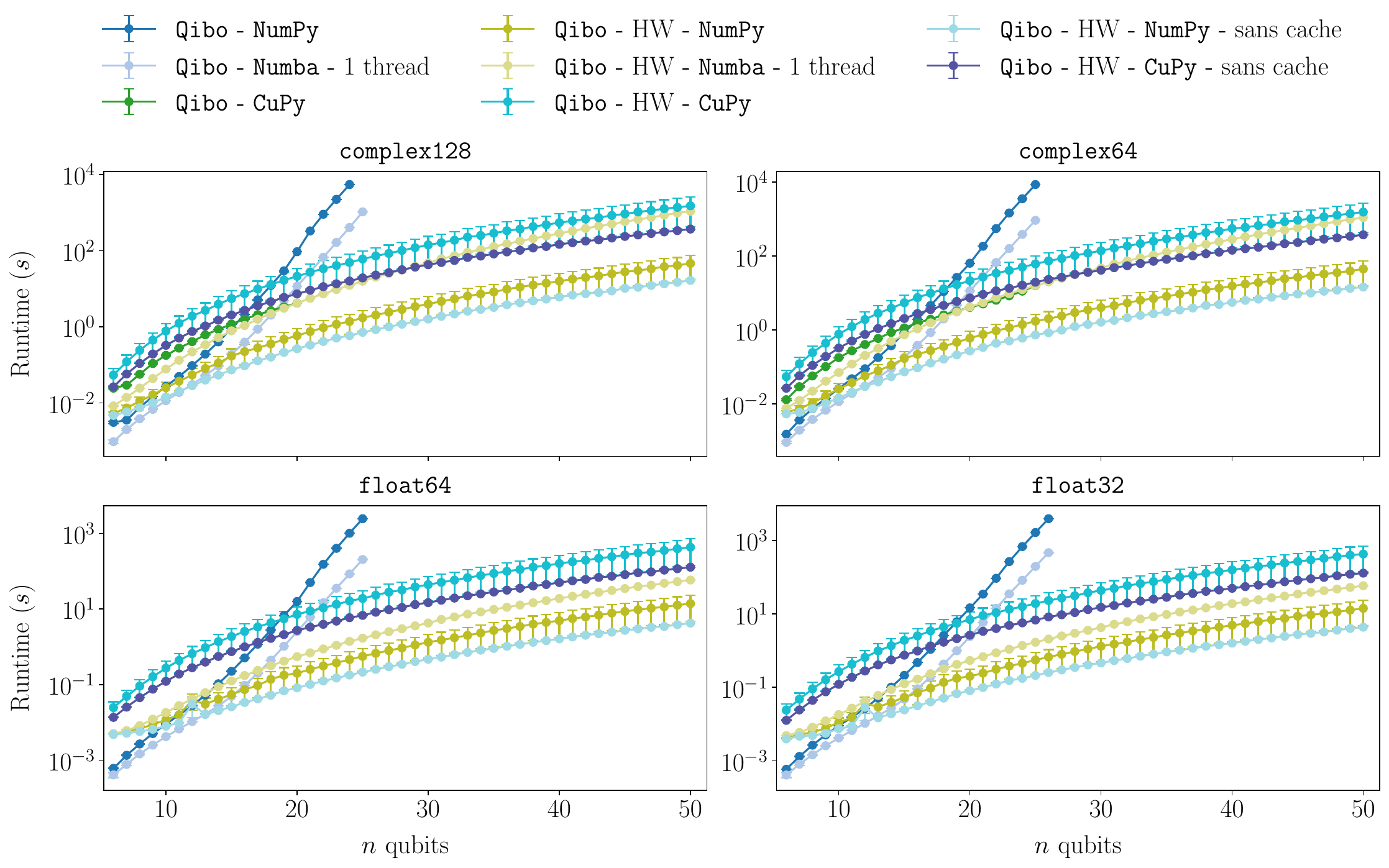}
\caption{\textbf{Runtime of the Hamming-weight encoder.}
Average runtime of the execution of the Hamming-weight encoder of Ref.~\cite{Farias2025} for weight $k = 4$ as a function of the number of qubits $n$, with the data types \texttt{complex128} (\emph{top left}), \texttt{complex64} (\emph{top right}), \texttt{float64} (\emph{bottom left}), and \texttt{float32} (\emph{bottom right}).
Curves labelled HW use the \texttt{HammingWeightBackend}, and the others use the dense statevector backends.
Each point is the mean over $11$ executions with different random data; the error bars are the standard error of the mean.
The ``sans cache'' curves exclude the first execution, in which the backend builds its index cache.}
\label{fig:hamming}
\end{figure*}

Figure~\ref{fig:hamming} compares the runtime of the weight-$4$ encoder on the \texttt{HammingWeightBackend} with the dense statevector backends, for $6 \leq n \leq 50$ and four data types.
The encoder has $\binom{n}{4}-1$ gates, so its cost grows polynomially even in the compressed representation, while the dense simulation grows exponentially.
The \texttt{HammingWeightBackend} on \NumPy becomes faster than the dense \NumPy backend at $n = 10$ to $13$, and faster than the dense \Numba backend at $n = 15$ or $16$, depending on the data type.
In what follows, times are averages over the $11$ executions, and those in parentheses exclude the first one, which builds the index cache.
At $n = 25$ with \texttt{float64}, the dense \NumPy backend takes $2.4\times10^3\,$s, while the \texttt{HammingWeightBackend} on \NumPy takes $0.56\,$s ($0.21\,$s).
The compressed simulation reaches $n = 50$, where the state has $230300$ amplitudes, in $14\,$s ($4.2\,$s) with \texttt{float64} and in $47\,$s ($17\,$s) with \texttt{complex128}.
Real data types are thus three to four times faster, which is relevant since many encoders and weight-preserving ansatze only need real amplitudes.
On this workload, which consists of a large number of gates acting on a small state, the \NumPy engine is the fastest.
The \Numba engine is about four times slower, and the \CuPy engine is the slowest, because each gate launches GPU kernels on arrays that are too small to benefit from the device.

In Sec.~\ref{sec:app_portfolio}, we use the backend to optimise a portfolio on $150$ qubits by simulating only the $\binom{150}{4} \approx 2\times10^{7}$ amplitudes of the relevant subspace.

%%%%%%%%%%%%%%%%%%%%%%%%%%%%%%%%%%%%%%%%%%%%%%%%%%%%%%%
\section{Applications}
\label{sec:applications}
%%%%%%%%%%%%%%%%%%%%%%%%%%%%%%%%%%%%%%%%%%%%%%%%%%%%%%%

\subsection{Portfolio optimisation on 150 qubits}
\label{sec:app_portfolio}

Selecting a portfolio of $k$ assets from $n$ is a cardinality-constrained combinatorial problem and a common benchmark for quantum optimisation.
Encoding each portfolio in a basis state of Hamming weight $k$ satisfies the constraint exactly, without penalty terms, and makes the problem a natural target for the \texttt{HammingWeightBackend}.
We select $k = 4$ out of $n = 150$ assets, the largest current constituents of the S\&P~500 by market capitalisation, by minimising the equal-weight Markowitz objective~\cite{Markowitz1952} $C(x) = x^{\mathsf{T}}\,\Sigma\,x/k^{2} - \mu^{\mathsf{T}}\,x/k$,
where $x \in \{0,1\}^{n}$ with $|x| = k$, and $\mu$ and $\Sigma$ are the annualised returns and covariances estimated from daily prices from January 2023 to December 2025.
A dense simulation of the $150$ qubits would need $2^{150} \approx 10^{45}$ amplitudes, but a weight-preserving circuit never leaves the weight-$4$ subspace, of dimension $\binom{150}{4} = 20\,260\,275$, and the \texttt{HammingWeightBackend} stores only these amplitudes ($162\,$MB), while still applying every gate of the circuit.

The ansatz is the Hamming-weight encoder of Ref.~\cite{Farias2025}, with $20\,260\,274$ RBS gates, trained with exact geodesic transport with conjugate gradients (EGT-CG)~\cite{FerreiraMartins2026} as implemented in \Qiboml~\cite{Qiboml2025}.
We adapted the implementation so that the cost Hamiltonian is passed as its diagonal in the weight-$4$ subspace and the gradient is computed analytically from the simulated state, without backpropagation.
Each loss evaluation runs the full encoder in about $2.5\,$s with the compiled backend.
The initial state is a mean-field guess that uses no information about the solution.

\begin{figure}[!t]
\centering
\includegraphics[width=\columnwidth]{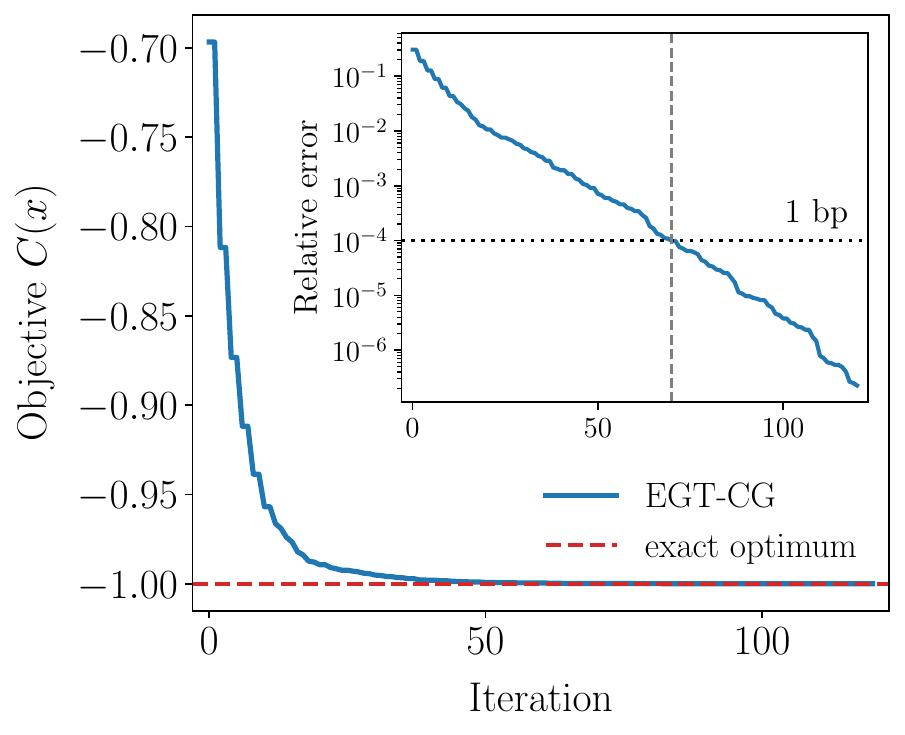}
\caption{\textbf{Portfolio optimisation with EGT-CG.}
Expected value of the objective $C(x)$, the annualised variance minus the expected return of the equal-weight portfolio, as a function of the EGT-CG iteration, for $k = 4$ out of $n = 150$ S\&P~500 assets, with the encoder executed on the \texttt{HammingWeightBackend}; the dashed line marks the exact optimum.
Inset: relative error with respect to the exact optimum; the dotted line marks one basis point, and the vertical dashed line marks the iteration at which it is reached.}
\label{fig:egt}
\end{figure}

The exact optimum, used here only as a reference, is obtained by brute force, as the smallest of the $\binom{150}{4}$ entries of the diagonal of the cost Hamiltonian that is passed to the optimiser.
As shown in Fig.~\ref{fig:egt}, EGT-CG reaches the exact optimum within one basis point, \ie a relative error of $10^{-4}$, after $70$ iterations and converges after $120$, with a relative error of $2\times10^{-7}$ and probability $0.99998$ on the optimal portfolio.
The run took $47\,$min ($887$ circuit executions) on a single CPU core.

\subsection{Predicting barren plateaus from the dynamical Lie algebra}
\label{sec:app_bp}

Before training a parametrised circuit, one would like to know whether its loss has a barren plateau, \ie whether the variance of the loss over the parameters, and with it the gradients, vanishes exponentially with $n$~\cite{Larocca2022, Ragone2024}.
For circuits generated by Pauli strings, Ref.~\cite{Ragone2024} shows that, if the circuit is deep enough for its unitaries to form a $2$-design over the dynamical Lie group $e^{\mathfrak{g}}$, the DLA $\mathfrak{g}$ is simple, and the observable satisfies $O \in i\,\mathfrak{g}$, the variance of $\mathcal{L}(\boldsymbol{\theta}) = \tr(U(\boldsymbol{\theta})\,\varrho\, U^{\dagger}(\boldsymbol{\theta})\, O)$ is $\textrm{Var}_{\boldsymbol{\theta}}[\mathcal{L}] = P_{\mathfrak{g}}(\varrho)\, P_{\mathfrak{g}}(O)/\dim \mathfrak{g}$, where $P_{\mathfrak{g}}(H) = 2^{-n}\,\sum_{P \in \mathfrak{g}} \tr(P\,H)^{2}$ is the purity of the projection of $H$ onto $\mathfrak{g}$, written here for a DLA spanned by Pauli strings $P$.
Evaluating it requires an explicit basis of $\mathfrak{g}$, not only its type and dimension, which is exactly what \texttt{lie\_closure} returns.
For a Pauli observable $O \in i\,\mathfrak{g}$ and $\varrho = \dyad{0}^{\otimes n}$, the formula reduces to $\textrm{Var}_{\boldsymbol{\theta}}[\mathcal{L}] = N_{Z}/\dim\mathfrak{g}$, where $N_{Z}$ is the number of strings of $\mathfrak{g}$ made only of $I$ and $Z$ (of $I$ and $X$ for $\varrho = \dyad{+}^{\otimes n}$), so no operator on the $2^{n}$-dimensional Hilbert space is ever formed.

\begin{figure}[!t]
\centering
\includegraphics[width=\columnwidth]{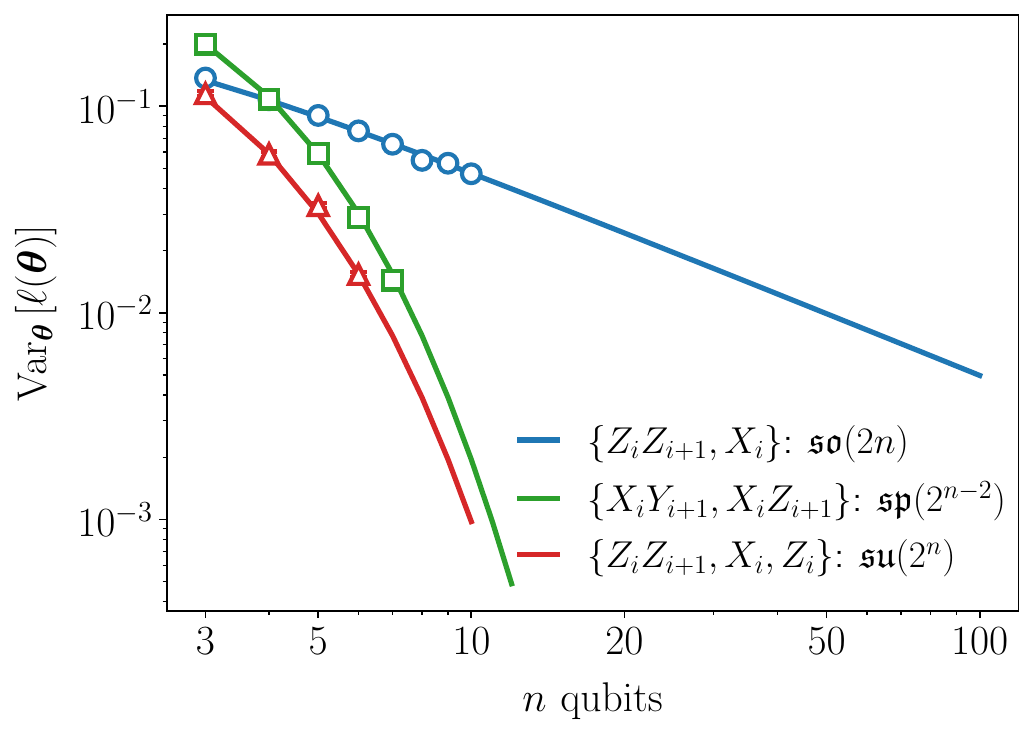}
\caption{\textbf{Loss variance of three ansatze.}
Variance of the loss $\mathcal{L}(\boldsymbol{\theta})$ over the parameters as a function of the number of qubits $n$, for the three ansatze of Sec.~\ref{sec:app_bp}, labelled by their generators and DLA.
Lines: prediction of Ref.~\cite{Ragone2024}, computed from the Pauli strings of the DLA returned by \texttt{lie\_closure}.
Markers: variance of $2000$ samples of the loss of deep random circuits; the error bars are standard errors.}
\label{fig:bp}
\end{figure}

We consider three ansatze on an open chain of $n$ qubits.
Each layer applies a rotation $e^{-i\theta_{j} G_{j}/2}$, with an independent angle, for every generator $G_{j}$ placed on every bond $(i, i+1)$ or site $i$.
The generators are ($i$) $\{Z_{i}\,Z_{i+1}, X_{i}\}$, the transverse-field Ising (free-fermion) ansatz, with $\varrho = \dyad{0}^{\otimes n}$ and $O = X_{0}$, whose DLA is $\mathfrak{so}(2\,n)$; ($ii$) $\{X_{i}\,Y_{i+1}, X_{i}\,Z_{i+1}\}$, class $\mathfrak{a}_9$ of Ref.~\cite{Wiersema2024}, with $\varrho = \dyad{+}^{\otimes n}$ and $O = X_{0}\,Y_{1}$, whose DLA is $\mathfrak{sp}(2^{n-2})$; and ($iii$) $\{Z_{i}\,Z_{i+1}, X_{i}, Z_{i}\}$, the Ising ansatz with an additional longitudinal field, with $\varrho = \dyad{0}^{\otimes n}$ and $O = X_{0}$, whose DLA is $\mathfrak{su}(2^{n})$.
The predicted variances (lines in Fig.~\ref{fig:bp}) coincide with $(n-1)/[n\,(2\,n-1)]$, $1/(2^{n-1}+1)$, and $1/(2^{n}+1)$, respectively.
The first ansatz is free of barren plateaus, while for the other two the variance vanishes exponentially, as $2^{-n}$, with prefactors that differ by a factor of two.
The prediction for the first ansatz on $100$ qubits, whose DLA has $19\,900$ elements, takes $28\,$s, and the largest exponential DLAs we computed, with about $10^6$ elements, take a few seconds.
To validate the predictions, we sampled the loss for $2000$ random parameter vectors with entries uniform in $[0, 2\,\pi)$, on the \NumPy backend, with circuits deep enough to be random over $e^{\mathfrak{g}}$ (between $4\,\dim\mathfrak{g}$ and $16\,\dim\mathfrak{g}$ angles).
The sampled variances (markers) agree with the predictions within the statistical uncertainty, but the required depth grows with $\dim\mathfrak{g}$, which restricts sampling to $n \leq 6$ for the third ansatz.

\subsection{Simulating the certification of GHZ states}
\label{sec:app_ghz}

Greenberger--Horne--Zeilinger (GHZ) states, $\ket{\textrm{GHZ}_n} = (\ket{0}^{\otimes n} + \ket{1}^{\otimes n})/\sqrt{2}$, are a standard benchmark of large-scale entanglement on quantum processors.
Since tomography is impossible at these sizes, their fidelity is certified using a few Pauli measurements, for instance, via direct fidelity estimation (DFE)~\cite{Flammia2011,daSilva2011}.
We simulate this protocol at the scale of current and near-term devices on the \texttt{CliffordBackend}, since the state is prepared by a Clifford circuit and the noise is a Pauli channel.

The state is prepared with a Hadamard gate and a chain of $n-1$ CNOTs, and after every gate, each qubit it acts on undergoes a Pauli error $X$, $Y$, or $Z$, each with probability $p/3$, \ie the depolarising channel $\varrho\mapsto(1-p)\,\varrho + \frac{p}{3}\,(X\varrho X + Y\varrho Y + Z\varrho Z)$, which the backend samples anew at every execution.
The fidelity is $F = 2^{-n}\,\sum_S \tr(S\,\varrho)$, where $S$ runs over the $2^{n}$ elements of the stabiliser group of $\ket{\textrm{GHZ}_n}$, generated by $X^{\otimes n}$ and $Z_{i}\,Z_{i+1}$.
Each DFE sample draws $S$ uniformly from the group, executes the noisy circuit once, and measures $S$ once by rotating the qubits in its support into the computational basis and measuring their parity on a single qubit using CNOTs.
These measurement gates are noiseless, so the estimate refers only to the prepared state.
The signed outcome is an unbiased estimate of $F$ with variance at most $1$, so $2000$ samples give a standard error below $0.023$ for every $n$, and measuring a single qubit keeps a sample below $0.6\,$s at $n = 2000$.

\begin{figure}[!t]
\centering
\includegraphics[width=\columnwidth]{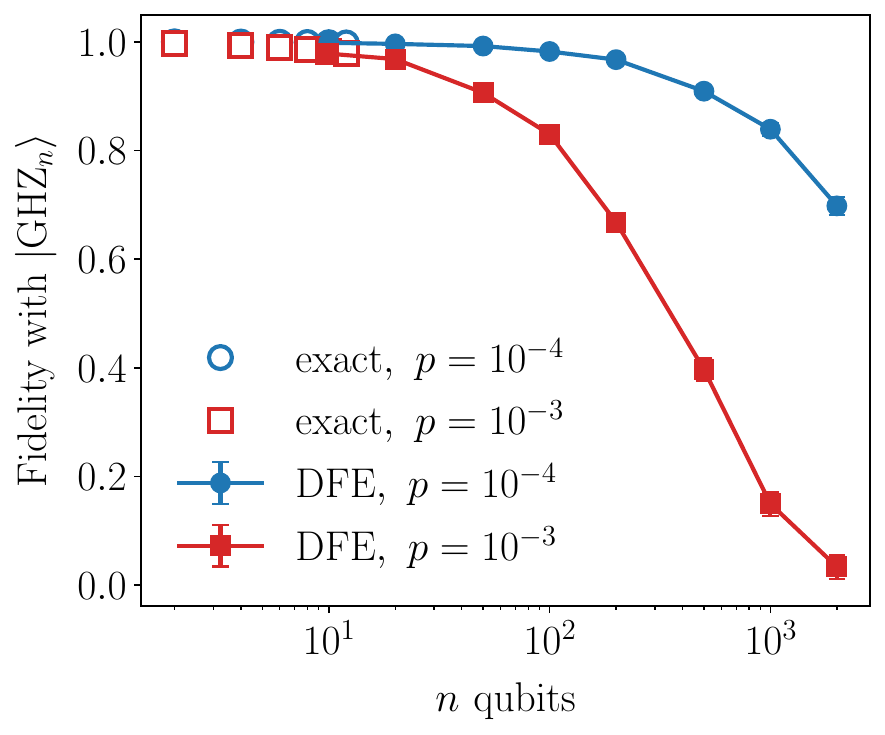}
\caption{\textbf{Fidelity of noisy GHZ states.}
Fidelity with $\ket{\textrm{GHZ}_{n}}$ as a function of the number of qubits $n$, for GHZ states prepared with a Hadamard gate and a CNOT chain under single-qubit Pauli errors of total probability $p$ after every gate.
Filled markers: direct fidelity estimation (DFE) on the \texttt{CliffordBackend}, with $2000$ samples; the error bars are standard errors.
Open markers: exact density-matrix simulation, for $n \leq 12$.}
\label{fig:ghz}
\end{figure}

Figure~\ref{fig:ghz} shows the estimates for $p = 10^{-4}$ and $p = 10^{-3}$ and $10 \leq n \leq 2000$.
The exact fidelity, computed with \texttt{fidelity} from a density-matrix simulation of the same circuit, is available for $n \leq 12$, and at $n = 10$ the estimates agree with it within one standard error.
All points are well described by the fit $F = e^{-1.86\, p n}$, \ie the fidelity depends only on the expected number of errors.
Since $F > 1/2$ certifies genuine multipartite entanglement~\cite{Guhne2009}, the largest state certified in our simulations for $p = 10^{-3}$ has $n = 200$ qubits, and the fit places the threshold at about $370$ qubits.

%%%%%%%%%%%%%%%%%%%%%%%%%%%%%%%%%%%%%%%%%%%%%%%%%%%%%%%
\section{Conclusions and outlook}
\label{sec:conclusion}
%%%%%%%%%%%%%%%%%%%%%%%%%%%%%%%%%%%%%%%%%%%%%%%%%%%%%%%

We presented \qinfo, the quantum information module of \Qibo, together with the result objects of its stabiliser and Hamming-weight simulators.

The examples illustrate typical uses of the module.
A few lines of code are enough to reproduce Page's formula, follow a Bell state across its separability threshold, read $T_{1}$ and $T_{2}$ off a Pauli transfer matrix, check that a quantum comb composes like the channels it is made of, or compute the dimension of a dynamical Lie algebra with millions of elements.
Since almost all functions share the backend abstraction of \Qibo, the same code runs on multi-threaded CPUs and GPUs.
For the largest objects, the multi-threaded and GPU backends are up to about an order of magnitude faster than the single-threaded implementations of the other libraries we tested, while \Stim remains faster for stabiliser circuits.
The two specialised simulators extend the reach of the module far beyond dense statevectors: random Clifford circuits on thousands of qubits, and Hamming-weight encoders on $50$ qubits.
The applications of Sec.~\ref{sec:applications} combine these tools: the optimisation of a $150$-qubit portfolio by simulating only the relevant Hamming-weight subspace, the prediction of barren plateaus from dynamical Lie algebras of $100$ qubits, and the certification of noisy GHZ states on thousands of qubits with the Clifford simulator.

Several directions remain open.
On the performance side, the Clifford engines are the main candidate for optimisation; in particular, bringing the runtime of the \Stim engine of \Qibo closer to that of \Stim itself requires reducing the cost of translating the circuit and of converting the tableau back to the format of \Qibo.
The compiled execution mode of the \texttt{HammingWeightBackend} used in Sec.~\ref{sec:app_portfolio} has not yet been merged, and the GPU engines of this backend require kernels suited to its small state size.
Full integration with \texttt{JAX} also remains open: \Qiboml already includes a \texttt{JAX} backend, but the module has not yet been tested on it, and the \texttt{HammingWeightBackend} does not support it.
On the functional side, natural extensions include backend-agnostic versions of the diamond norm, without \texttt{cvxpy}, and of \texttt{link\_product}, a re-orthogonalising \texttt{lanczos}, further magic measures beyond the stabiliser R{\'e}nyi entropy, such as the robustness of magic~\cite{Howard2017} and the stabiliser extent~\cite{Bravyi2019}, mixed-state versions of the concurrence and of the entanglement of formation, the conversion of Clifford tableaux to and from the formats of other stabiliser simulators, and tighter integration of the quantum network formalism with the circuit and noise models of \Qibo.
Beyond these, we plan to extend the module to include the resources and figures of merit for fault-tolerant quantum computation, such as non-Clifford gate counts, logical error rates, and code distances.
Finally, because the module runs on the same stack that controls quantum hardware via \Qibolab and \Qibocal, the quantities it computes can be evaluated directly on experimental data, enabling the computation of fidelities, entropies, and channel representations from tomography or calibration data.

\begin{acknowledgments}
We thank Jadwiga Wilkens for the availability of the \emph{Quantum Circuit Library}~\cite{Wilkens2023}.
Generative AI tools assisted with consistency checks and language editing.
The authors revised the manuscript and take responsibility for its content.
\end{acknowledgments}

\bibliographystyle{apsrev4-2-italic}
\bibliography{references}

\appendix

%%%%%%%%%%%%%%%%%%%%%%%%%%%%%%%%%%%%%%%%%%%%%%%%%%%%%%%
\section{Benchmark setup}
\label{sec:benchmark_setup}

Throughout the paper, we compare the runtime of selected \qinfo functions with their counterparts in other open-source libraries.
We chose functions for which equivalent implementations exist in other libraries; the \texttt{HammingWeightBackend} is compared with the dense backends of \Qibo.
The libraries and the hardware configurations used for each are listed in Table~\ref{tab:libraries}.
\QuTiP was run with its default data layer, without the \texttt{qutip-jax} or \texttt{qutip-cupy} plugins, and \PennyLane with its default CPU implementations; their GPU options were not benchmarked.
For \Qibo, we benchmark the \NumPy backend, the \Numba backend of \Qibojit with $1$, $8$, and $16$ threads, the \CuPy backend of \Qibojit, the \TensorFlow backend of \Qiboml on CPU and GPU, and its \PyTorch backend on CPU.
Except for Fig.~\ref{fig:lie}, the CPU benchmarks were run on an AMD EPYC~7773X 64-Core processor, and the GPU benchmarks on an NVIDIA RTX~A6000.
The Lie-closure benchmarks of Fig.~\ref{fig:lie} and the applications of Sec.~\ref{sec:applications} were run on a laptop with an Intel Core i9-12900H CPU, using one thread per worker process.
Except for Fig.~\ref{fig:lie}, every run was a Slurm job, and the number of threads in each label is the number of CPU cores allocated to that job. All other libraries ran in single-core jobs.
The thread pools of \Numba, which \Qibojit sizes from the cores available to the process, and of the BLAS and LAPACK libraries called by \NumPy and \texttt{SciPy} follow this allocation, so these single-thread runs were confined to one core.
The CPU runs of \TensorFlow in Fig.~\ref{fig:entropy}, however, coincide with its GPU runs and, for $n \geq 12$, are more than ten times faster than the \NumPy backend, so they were most likely not confined to a single core.

\begin{table}[t]
\small
\begin{tabularx}{\columnwidth}{@{}>{\raggedright\arraybackslash}X>{\raggedright\arraybackslash}p{0.27\columnwidth}@{}}
\toprule
\textbf{Library} & \textbf{Hardware} \\
\midrule
\Qibo \texttt{0.3.6}~\cite{Efthymiou2021} with \Qibojit \texttt{0.1.17}~\cite{Efthymiou2022} and \Qiboml \texttt{0.1.1}~\cite{Qiboml2025} & single- and multi-thread CPU, GPU \\
\Qiskit \texttt{2.2.3} with \QiskitAer \texttt{0.17.2}~\cite{Qiskit2024} & single-thread CPU \\
\Cirq \texttt{1.4.0}~\cite{Cirq2024} & single-thread CPU \\
\QuTiP \texttt{5.2.2}~\cite{Qutip2026} & single-thread CPU \\
\PyQuil \texttt{4.17.0}~\cite{Pyquil2016} with \Forest \texttt{0.9.0}~\cite{Forest2019} & single-thread CPU \\
\PennyLane \texttt{0.44.0}~\cite{Pennylane2022}; \texttt{0.45.1} in Fig.~\ref{fig:lie} & single-thread CPU \\
\Stim \texttt{1.13.0}~\cite{Gidney2021} & single-thread CPU \\
\bottomrule
\end{tabularx}
\caption{Libraries used in the benchmarks and the hardware on which they were run.}
\label{tab:libraries}
\end{table}

Unless stated otherwise, each data point is the mean over $10$ independent calls with different random inputs, and the error bars are the standard error of the mean in Figs.~\ref{fig:random_statevector}, \ref{fig:clifford_depth}, and \ref{fig:hamming}, and the standard deviation in Figs.~\ref{fig:entropy} and \ref{fig:metrics}.
The inputs are generated before the timer starts, and for \Qibo backends a small circuit is executed beforehand to initialise the backend.
This does not initialise the routines used by the benchmarked function itself, and the other libraries were not warmed up, so the first call for each data point may incur one-time costs such as library loading, just-in-time compilation, and device setup.
Some backends indeed show a slow first call, which inflates the upper error bar of the affected points; on a logarithmic axis, the corresponding lower error bar is then masked because it extends below zero.
This is most likely the origin of the isolated horizontal caps that appear above certain curves.
For the \CuPy and \TensorFlow GPU backends, the timer is stopped when the function returns, without synchronising the device.
Since GPU kernels are launched asynchronously, for functions whose last operations are asynchronous kernels, namely \texttt{random\_statevector}, \texttt{random\_density\_matrix}, and the fidelity of pure states, the reported times measure the launch of the kernels rather than their execution, and their averages are dominated by the first call, which also initialises the device.
These times are therefore not indicative of the GPU runtime, and we do not quote speed-ups for them.

Some comparisons require further remarks.
In Fig.~\ref{fig:metrics}, the \Cirq fidelity and the \Qiskit purity include their default input validation in the timings, which was disabled for the \Qiskit fidelity, and \QuTiP returns the square root of the fidelity.
In Fig.~\ref{fig:clifford_qubits}, \Qiskit was run with \texttt{AerSimulator(method="extended\_stabilizer")} rather than with the standard tableau method, \texttt{method="stabilizer"}.
\Stim received each $S^{\dagger}$ gate as the sequence $YSY$, which triples the number of those gates.
In Fig.~\ref{fig:clifford_depth}, the labels on the horizontal axis do not give the number of blocks $D$: the circuit labelled with the $j$-th entry of the list $0, 1, \dots, 9$, $10, 20, \dots, 90$, $100, 200, \dots, 900$, $1000, 2000, \dots, 9000$ has $D = j$ blocks, so that the labels $0$, $9$, $10$, $1000$, and $9000$ correspond to $D = 1$, $10$, $11$, $29$, and $37$.
In addition, all single-qubit Clifford gates were sampled with the same seed, so that every single-qubit layer applies the same gates to every qubit and the $20$ circuits of each data point are identical; the error bars thus reflect the run-to-run variation of a single circuit.

%%%%%%%%%%%%%%%%%%%%%%%%%%%%%%%%%%%%%%%%%%%%%%%%%%%%%%%
\section{Validation of the Lie closure}
\label{sec:lie_validation}

We validated \texttt{lie\_closure} against the classification of Ref.~\cite{Wiersema2024}, which gives in closed form the DLA generated by every set of translation-invariant $2$-local Pauli interactions on an open chain, with each interaction on each bond taken as a separate generator.
For all $28$ classes of that classification and $3 \leq n \leq 10$, the dimensions computed by \texttt{lie\_closure} agree in all $216$ cases with those of the algebras given there, including the classes whose algebra depends on $n \bmod 8$ and on $n \bmod 6$.
The largest of these algebras, $\mathfrak{su}(2^{10})$, has $1\,048\,575$ elements and is computed in $2.6\,$s.
\\

%%%%%%%%%%%%%%%%%%%%%%%%%%%%%%%%%%%%%%%%%%%%%%%%%%%%%%%
\section{Gates accepted by the \texttt{HammingWeightBackend}}
\label{sec:hw_gates}

The \texttt{HammingWeightBackend} of \Qibo~\texttt{0.3.6} accepts the gates below, which map every computational-basis state to a superposition of basis states of the same Hamming weight, together with measurements:
\begin{itemize}[nosep]
\item single-qubit diagonal gates: \texttt{I}, \texttt{Z}, \texttt{S}, \texttt{SDG}, \texttt{T}, \texttt{TDG}, \texttt{RZ}, and \texttt{U1};
\item two-qubit diagonal gates: \texttt{CZ}, \texttt{CRZ}, \texttt{CU1}, and \texttt{RZZ};
\item two-qubit gates that mix $\ket{01}$ and $\ket{10}$: \texttt{SWAP}, \texttt{iSWAP}, \texttt{SiSWAP}, \texttt{SiSWAPDG}, \texttt{FSWAP}, \texttt{GIVENS}, \texttt{RBS}, \texttt{RXXYY}, \texttt{fSim}, \texttt{SYC}, and \texttt{GeneralizedfSim};
\item multi-qubit gates: \texttt{CCZ}, and \texttt{GeneralizedRBS} when its two sets of qubits have the same size;
\item gates that preserve the weight only for particular angles: \texttt{RX}, \texttt{RY}, \texttt{PRX}, \texttt{U3}, \texttt{U1q}, \texttt{CRX}, \texttt{CRY}, \texttt{CU3}, \texttt{RXX}, \texttt{RYY}, \texttt{RZX}, and \texttt{MS}, when the relevant angle is a multiple of $2\,\pi$, and \texttt{DEUTSCH}, when it is a multiple of $\pi$;
\item \texttt{Unitary} gates that the user declares to be weight-preserving.
\end{itemize}
Channels and density-matrix simulation are not supported.

\end{document}